\documentclass[12pt]{article}
\usepackage{amsmath,amsfonts,amssymb}

\usepackage{mathtools}
\usepackage{hyperref}
\usepackage{placeins}
\usepackage[bbgreekl]{mathbbol}
\usepackage{bbm,dsfont}
\usepackage{graphicx}
\usepackage{graphics}

\usepackage{color}
\usepackage{epsfig}
\usepackage{psfrag}	
\usepackage{tikz}
\usetikzlibrary{snakes}
\usepackage{slashed}
\usepackage{ulem}
\usepackage[font=small,labelfont=bf,width=1\textwidth]{caption}
\usepackage{comment}
\usepackage[all]{xy}
\usepackage{multirow}
\usepackage{float}
\usepackage{tensor}
\usepackage{multirow}
\usepackage{booktabs}
\usepackage{fancyhdr}
\usepackage{upgreek}
\usepackage[T1]{fontenc}
\usepackage[numbers,sort&compress]{natbib}

\usepackage{color}

\newcommand \be{\begin{eqnarray}}
	\newcommand \ee{\end{eqnarray}}
\newcommand{\ft}[2]{{\textstyle\frac{#1}{#2}}}
\numberwithin{equation}{section}

\def\ie{\textit{i.e.} }
\def\eg{\textit{e.g.} }
\def\lr{light-ray }
\def\rhs{{right-hand-side} }

\DeclareMathOperator{\diag}{diag}

\def\bR {\mathbb{R}}

\def\bmF\mathbbm{F}
\def\bmD\mathbbm{D}

\newcommand{\bea}{\begin{eqnarray}}
	\newcommand{\eea}{\end{eqnarray}}
\newcommand{\beq}{\begin{equation}}
	\newcommand{\eeq}{\end{equation}}
\newcommand{\bal}{\begin{equation}\begin{aligned}}
		\newcommand{\eal}{\end{aligned} \end{equation}}

\newcommand{\vev}[1]{{\left< {#1} \right>}}

\newcommand{\address}[1]{\vbox{\center\em#1}}
\renewcommand{\title}[1]{\vbox{\center\huge{#1}}\vspace{5mm}}

\newcommand{\cA}{{\mathcal A}}

\newcommand{\cD}{{\mathcal D}}
\newcommand{\cE}{{\mathcal E}}
\newcommand{\cF}{{\mathcal F}}

\newcommand{\cH}{{\mathcal H}}

\newcommand{\cK}{{\mathcal K}}
\newcommand{\cL}{{\mathcal L}}
\newcommand{\cM}{{\mathcal M}}
\newcommand{\cN}{{\mathcal N}}

\newcommand{\cQ}{{\mathcal Q}}
\newcommand{\cT}{{\mathcal T}}
\newcommand{\cR}{{\mathcal R}}
\newcommand{\cO}{{\mathcal O}}
\newcommand{\cS}{{\mathcal S}}

\newcommand{\cI}{{\mathcal I}}
\newcommand{\cX}{{\mathcal X}}

\newcommand{\cU}{{\mathcal U}}

\newcommand{\al}{\alpha}

\renewcommand{\sl}{\mathfrak{s}\mathfrak{l}}

\newif\ifshowexcursus

\newcommand{\excursus}[2]{%
	\ifshowexcursus
	{\vspace{0.3cm}\color{gray}\noindent\textbf{#1}\newline #2}\newline\newline
	\fi
}

\begin{document}
	
	\begin{titlepage}
		\begin{center}
			
			\vspace*{20mm}
			
			\title{Light-ray charge operator algebra}
			
			\vspace{5mm}
			
			\renewcommand{\thefootnote}{$\alph{footnote}$}

		Eduardo Casali$^1$ and Riccardo Giordana Pozzi$^{1,2,3,4}$

\vskip 6mm

\address{
$\,^1$Departamento de Física Matemática, Instituto de Física, Universidade de São Paulo,\\
Rua do Matão 1371, São Paulo, SP 05508-090, Brazil\,,\\[0.15cm]
$\,^2$Dipartimento di Scienze Fisiche, Informatiche e Matematiche, \\
Universit\`a di Modena e Reggio Emilia, via Campi 213/A, 41125 Modena, Italy,\\[0.15cm]
$\,^3$INFN, Sezione di Bologna, via Irnerio 46, 40126 Bologna, Italy\\[0.15cm]
$\,^4$ICTP, International Centre for Theoretical Physics,\\
Strada Costiera 11, 34151, Trieste, Italy
}

\vskip 5mm

\tt{ecasali@usp.br, riccardo.pozzi@unimore.it}

			\renewcommand{\thefootnote}{\arabic{footnote}}
			\setcounter{footnote}{0}
			
		\end{center}
		
		\vspace{8mm}
		\abstract{
			\normalsize{
				\noindent
               We compute the commutation relations of light-ray operators associated with global symmetry charges, which we call light-ray charge operators. By leveraging the fact that these operators are local densities of global charges, we show that their commutators are fixed by symmetry and locality, up to additional terms that we constrain with unitarity. We also extend this framework to a class of light-ray operators that are not densities of global charges. On a null plane, we find that the local $\mathfrak{sl}(2,\mathbb{R})$ light-ray algebra of the ANEC operator and its first two moments. At null infinity, we reproduce the generalized BMS light-ray algebra and find extensions obtained by adding further light-ray operators. In particular, we find an extension obtained by including the light-ray operators associated with dilatations and a $\mathfrak{sl}(2,\mathbb{R})$ extension. Upon smearing, these give the $d$-dimensional generalized BMS algebra and its conformal extensions.
		
		}}
		\vfill
		
	\end{titlepage}
	\tableofcontents

    \newpage
	
\section{Introduction and summary}

In recent years, conformal field theories (CFTs) in Lorentzian signature have attracted rapidly growing attention. In particular, techniques that exploit the causal and analytic structure of these theories have led to a much deeper understanding: from causality constraints \cite{Hartman:2015lfa} and the relation between Euclidean CFT and the CFT axioms \cite{Kravchuk:2020scc,Kravchuk:2021kwe} to the conformal Regge limit \cite{Cornalba:2007fs, Costa:2012cb}, the proof of the averaged null energy condition (ANEC) \cite{Hartman:2016lgu, Faulkner:2016mzt} and the Lorentzian inversion formula \cite{Caron-Huot:2017vep}.

In many of these developments, \lr operators play a central role \cite{Kravchuk:2018htv}. These are non-local operators that, at appropriate integer spins, reduce to light transforms of local operators (integrals along null lines), whereas for non-integer spins they have no local counterpart. Crucially, they provide an operator interpretation of the analytic continuation in spin of the OPE data given by the Lorentzian inversion formula. They also control the Regge limit, which is dominated by the exchange of the leading \lr trajectory \cite{Kravchuk:2018htv}; see also \cite{Kologlu:2019mfz, Chang:2020qpj, Henriksson:2023cnh}.

Among \lr operators, the ANEC operator
is a fundamental example. Placed at future null infinity, it measures the flux of energy escaping in a given direction, and thus provides an idealized model of a calorimeter. The energy operator has long been a central object in collider physics. It has been first introduced to study QCD in \cite{Sterman:1975xv} and later formulated in terms of the stress-tensor \cite{Sveshnikov:1995vi, Korchemsky:1999kt}; see \cite{Moult:2025nhu} and references therein for a comprehensive review. This framework was then brought to CFTs, leading to the notion of a conformal collider \cite{Hofman:2008ar}. In a CFT, conformal symmetry strongly constrains the correlation functions of energy-flux operators, and requiring the measured energy to be positive, leads to bounds on the CFT data \cite{Hofman:2008ar,Cordova:2017zej,Hofman:2016awc}. Since then, conformal colliders, detectors and event shapes in CFTs have become a broad line of research \cite{Belitsky:2013xxa, Belitsky:2013bja, Kologlu:2019mfz, Korchemsky:2021htm, Caron-Huot:2022eqs, Chang:2020qpj, Korchemsky:2021okt, Gonzo:2020xza}.

All these analyses have found interesting applications also in other fields. For example, in celestial holography \cite{Strominger:2017zoo,Pasterski:2021raf}, the Regge limit has been recently formulated for celestial correlators \cite{Casali:2026epz} and light-ray operators appear in celestial OPEs \cite{Guevara:2021tvr,Hu:2022syq}. Moreover, detector operators realize celestial symmetries \cite{Hu:2023geb} and stress-tensor light-ray operators generate the wedge of $\cL w_{1+\infty}$ in four-dimensional CFTs \cite{Himwich:2025ekg, Himwich:2026exq} and an $\cL_\Lambda w_{1+\infty}$ algebra in three-dimensional CFTs \cite{Strominger:2026ota}. Other applications concern null line defects, some of which are expected to be realized as exponentials of light-ray operators \cite{Erramilli:2025pfh}.

In dealing with energy correlators, one encounters products of energy-flux operators and their interpretation as simultaneous measurements relies on detectors placed in different directions commuting.
 This raises the more general question of the algebra of \lr operators, including their commutators at coincident points. Besides the ANEC, one can consider other \lr operators built out of the stress tensor, such as higher moments of the ANEC, obtained by adding powers of the null coordinate, or mixed null-spatial (null-angular in the conformal compactification) components. Integrated over the transverse directions, these reproduce the global conformal charges, while their local versions generate the symmetry algebra of the corresponding \lr operators. A prominent example is the Bondi--van der Burg--Metzner--Sachs (BMS) algebra, which was shown to emerge from a local algebra of \lr operators after a suitable smearing \cite{Cordova:2018ygx}. That derivation relied on an ansatz and on quantum-number matching; a more general analysis is considerably harder, as it requires either the explicit evaluation of stress-tensor commutators \cite{Besken:2020snx} or explicit computations in specific theories, such as free and holographic CFTs \cite{Belin:2020lsr}.
More recently, it was shown that every three-dimensional CFT admits an $\mathcal{L}_\Lambda w_{1+\infty}$ symmetry algebra, generated by the ANEC operator, its conformal descendants and their commutators \cite{Strominger:2026ota}. 

All these results point to a deep connection between symmetry generators and \lr operators. Investigating this connection is the main goal of this work. In particular, we undertake a symmetry based approach in order to compute universal contributions that appear in the \lr operators commutators. We then focus on those operators which can be regarded as local densities of the global symmetry generators, which thereby are dubbed as \lr charge operators to distinguish them from more generic \lr operators. Operators of this kind can be built out of the knowledge of the Killing vector of the associated generator. For example, by specifying a light sheet we can define
\begin{equation*}
	\cQ_\xi(x^\perp) = \int_{-\infty}^\infty dx^- T_{-\nu}(x^-,x^+,x^\perp)\xi^\nu(x^-,x^+,x^\perp) \Bigl\vert_{x^+=0}\,,
\end{equation*}
which, integrated over the orthogonal directions, reproduces the global charge $Q_\xi$.

From this identification we can infer the commutation relations of the \lr charge operators by studying the algebra of the global charges. In particular, by taking the commutator on the same light-sheet (in the example above $x^+=0$) and enforcing microcausality, we find a local expression
\begin{equation*}
	[\cQ_{\xi_1}(x_1^\perp)\,, \cQ_{\xi_2}(x_2^\perp)]=i\delta(x^\perp_{12}) \cQ_{[\xi_1,\xi_2]}(x^\perp_2)-i\partial_{x_2^A}\Bigl(\delta(x^\perp_{12})\cH^A_{\xi_1,\xi_2}(x_2^\perp)\Bigr)+i\partial_{x_1^A}\Bigl(\delta(x^\perp_{12})\cH^A_{\xi_2,\xi_1}(x_1^\perp)\Bigr)\,,
\end{equation*}
which is fixed entirely by the Killing vectors and their algebra.  
In particular, the first contribution is that expected from the global charge algebra and the other terms arise from the divergences contributions, which in defining the global charge vanish upon integration, but for \lr charges they enrich the commutator expression; for their explicit expression see \eqref{eq. boundary lightray oper explicit}.

The discussion can be further generalized to other cases beyond \lr charge operators; we distinguish two. 
The first one is obtained by taking a Killing vector  $v=\xi$  and a generic vector $w$.
The second case is obtained by taking both $v$ and $w$ built from specific linear combinations of the Killing vectors, such as
\begin{equation*}
    v^\rho(x) = \sum_i \alpha_i(x^\perp) \xi^\rho_i(x)\implies\cQ_v(x^\perp)=\sum_i \alpha_i(x^\perp) \cQ_{\xi_i}(x^\perp)\,.
\end{equation*}
Both leads to the same structural form
\begin{align*}
	[\cQ_{v}(x_1^\perp)\,, \cQ_{w}(x_2^\perp)]=& i\delta(x^\perp_{12}) \cQ_{[v,w]}(x^\perp_2)-i\partial_{x_2^A}\Bigl(\delta(x^\perp_{12})\cH^A_{v,w}(x_2^\perp)\Bigr)+i\partial_{x_1^A}\Bigl(\delta(x^\perp_{12})\cH^A_{w,v}(x_1^\perp)\Bigr)\nonumber\\
	&-i\delta(x^\perp_{12})\cA_{v,w}(x_2^\perp)+i\delta(x^\perp_{12})\cA_{w,v}(x_1^\perp)\,.
\end{align*}
where, in addition to the previous part, we obtain, in this case, additional terms related to the non-conserved currents; see \eqref{eq. light ray non-conservation term} for its explicit form. Crucially, these expressions allows for generalizations of the commutation relations beyond the \lr charge operators.

With all this machinery in hands, we compute the algebra involving \lr charge and \lr operators. The first case we discuss discuss is the BMS-\lr charge algebra, finding consistence with \cite{Cordova:2018ygx}. 

Then, we investigate the algebra generated by the \lr operators
\begin{equation*}
	\cL_m(x^\perp) = \int dx^- (x^-)^{m+1} T_{--}(x^-,x^\perp)\Bigr\vert_{x^+=0}.
\end{equation*}
Exploiting the discussion summarized above, we find that they satisfy the $\sl(2,\bR)$ algebra
\begin{equation*}
	[\cL_m(x_1^\perp),\cL_n(x_2^\perp)]= -i\delta(x_{12}^\perp)(m-n)\cL_{m+n}(x_2^\perp),
\end{equation*}
with $m,n=-1,0,1$.
Since the symmetry arguments allows us to constrain the universal part of the commutator, we rely on unitarity bounds of the CFT to exclude additional terms that could appear. Under some assumptions on the possible allowed \lr operators, see \cite{Cordova:2018ygx}, this procedure allow us to show that the algebra above is exact and universal for unitary CFTs in $d\leq 6$-dimensions. It is thus the same regardless of the order at which the analysis is conducted, \eg strong or weak coupling, the algebra above remain unchanged.

The same discussion can also be performed in other coordinates, \eg Bondi, which makes the applications to detector physics more apparent. In these cases, a similar universal relation can be obtain with the difference that derivatives over the orthogonal directions are simply replaced by the covariant derivative on the sphere (denoted by $D_A$); see subsection \ref{subsec. Detector algebra} for the full analysis.

We thus continue the exploration of \lr charge operator algebras, now in Bondi coordinate. We find the generalized BMS-\lr algebra whose non-vanishing commutators are
\begin{equation*}
    [\cR(V_1),\cR(V_2)]= i\hat\delta(y_{12})\cR([V_1,V_2])-i \Bigl[D^{(2)}_{A}\Bigl(\hat\delta(y_{12})V^{A}_1 (y_2)\cR(V_2(y_2))\Bigr)- 1\leftrightarrow 2\Bigr]\,,
\end{equation*}
\begin{equation*}
	[R(V^A(y_1)),\cE(y_2)]=-i\frac{\psi_V(y_2)}{d-2}\hat{\delta}(y_{12})\cE(y_2)-i D_{y_2}^A\Bigl(\gamma_{AB}\hat{\delta}(y_{12})V^B(y_2)\cE(y_2)\Bigr)\,,
\end{equation*}
with $V^A$ a smooth vector on the sphere and $\psi_V=D\cdot V$. Smeared, it reproduces the generalized BMS algebra.
In these cases, one can explain the appearance of the additional terms, expected by the quantum number matching and closure, from a symmetry point of view. By similar methods we also identify a $\sl(2,\bR)$ algebra for the generalized ANEC operators, \cite{Belin:2020lsr, Besken:2020snx}.

Interestingly, we find that in conformal theories the discussion can be extended by adding additional \lr operators. In particular, by adding
\begin{equation*}
    \cD(y) = \lim_{r\rightarrow \infty}r^{d-2} \int du\, u T_{uu}(u,r,y)\,,
\end{equation*}
which corresponds to the local density of the dilatation generator.
We can extend the algebra above with the additional commutator
\begin{equation*}
    [\cD(y_1),\cE(y_2)]=-i \hat{\delta}(y_{12})\cE(y_2)\,,\qquad  [\cD(y_1),\cR(V(y_2))] = i D_A(\hat{\delta}(y_{12})V^A\cD(y_2))\,.
\end{equation*}
Overall, we obtain an extension of the generalized BMS-\lr algebra which, also in this case, we find to be exact for all $d$.
Crucially, upon smearing, they provide a conformal extension to the BMS algebra which reads
\begin{align*}
        [\cT[f],\cT[g]]&=0\,,\\
    	[\cT[f],R[V]] &=i \cT[f']\,,\qquad f'= \frac{\psi_V(y)f(y)}{d-2}-V^A(y)\partial_A f(y)\,,\\
        [\cR[V_1],\cR[V_2]]&=i\cR[Y']\,,\qquad V'^A = [V_1,V_2]^A\,,\\
        [\cT[g]],\cD[f]&=i \cT[f']\,,\qquad f' = f\, g\,,\\
        [\cR[V^A],\cD[f]] &= i \cD[f']\,,\qquad f'=V^A D_Af\,,
\end{align*}
where the $\cD[f]$ has the interpretation of superdilatations which can be understood as the generator parameterizing  dilatation analog of the supertranslations $\cT[f]$.
Interestingly, the same algebra was also obtained independently, by an asymptotic symmetry study in \cite{Donnay:2020fof}.

Motivated by the light-cone setup, which produces an $\sl(2,\bR)$ algebra for the \lr operators, we consider a further extension to the algebra above by introducing  
\begin{equation*}
    \cL_n(y) = \lim_{r\rightarrow \infty}r^{d-2} \int du\, u^{n+1} T_{uu}(u,r,y)\,.
\end{equation*}
For $n=-1,0,1$ this produces the $\sl(2,\bR)$. When including also the $\cR(Y)$ we obtain a $\sl(2,\bR)$-extension to the generalized BMS-\lr algebra discussed above. Explicitly this reads
\begin{align*}
	[\cL_m(y_1),\cL_n(y_2)]&= -i\hat{\delta}(y_{12})(m-n)\cL_{m+n}(y_2)\,,\\
    [\cR(Y^A(y_1)),\cL_n(y_2)]&= i\,n \frac{\psi}{d-2}\hat{\delta}(y_{12})\cL_n(y_2)-iD_A(\hat{\delta}(y_{12})Y^A(y_2) \cL_n(y_2))\,.
\end{align*}
We show then that this algebra is exact up to $d\leq6$. For higher dimensional cases the appearance of additional \lr operators cannot be ruled out just by unitarity and symmetry considerations.
Upon smearing we obtain
\begin{align*}
    [\cL_m[f]],\cL_n[g]]&=-i(m-n) \cL_{n+m}[f']\,,&& f' = f\, g\,,\\
    [\cR[Y],\cL_n[f]]&=i  \cL_n[f']\,,\qquad &&f' =n \frac{f\,\psi}{d-2}+Y^AD_A f\,,\\
    [\cR[Y_1],\cR[Y_2]]&=i\cR[Y']\,,\qquad &&Y'^A = [Y_1,Y_2]^A\,,
\end{align*}
where the BMS algebra can be re-obtained by taking $n=-1$, by keeping $n=-1,0$ only the algebra of \cite{Donnay:2020fof} is reproduced while retaining all of the three $n=-1,0,1$ we find a $\sl(2,\bR)$ extension of the generalized BMS algebra.\\


The paper is organized as follows. In section \ref{sec. Light-ray commutation relations}, we obtain the universal contributions of commutation relations involving \lr charge operators both in light-cone and Bondi coordinates and we discuss generalizations to non-\lr charge operators. In section \ref{sec. applications}, we discuss applications of the commutator expression obtain to identify a number of \lr operator algebras. 
In section \ref{app. Constraining the allowed terms}, we constrain the appearance of additional terms to the algebras discussed.
Finally, we collect in the appendices some technical details that accompany the main text.

\section{Light-ray commutation relations}\label{sec. Light-ray commutation relations}
We begin by working out the relations between light-ray charges and global topological charges. We will see how the symmetry algebra of the topological charges is intimately related to the algebra of \lr operators through their boundary terms. We will see that these  boundary terms provide local modification that in other contexts  appears from ansatz and quantum number fixing, as for example form \cite{Cordova:2018ygx}. Their form will be completely determined by specific expressions involving Killing vectors.

\subsection{Light-ray operators as local charges}\label{subsec. Light-ray operators as local charges}
We start from the definition of global spacetime symmetries that given in terms of a local stress tensor. The conserved charge associated with a symmetry generated of parameter $\xi$ is defined as
\begin{equation*}
	Q_\xi = \int_\Sigma \star j_\xi ,
\end{equation*}
where $\Sigma$ is a codimension-one hypersurface and
\begin{equation*}
	\star j_\xi =
	\frac{\sqrt{|g|}}{(d-1)!}
	\epsilon_{\mu\nu_1\cdots\nu_{d-1}}
	j^\mu_\xi(x)\,
	dx^{\nu_1}\wedge\cdots\wedge dx^{\nu_{d-1}}.
\end{equation*}
Recall that the current is defined up to an improvement term of the form
\begin{equation*}
	j_\xi \longrightarrow j_\xi+\star d\star f_\xi\,,
\end{equation*}
where $f_\xi$ is a two-form. This transformation leaves the charge invariant provided the corresponding boundary contribution vanishes. As we will see, this two-form will play a crucial role in defining the \lr operator commutator relations.

Depending on the choice of hypersurface $\Sigma$, the same conserved charge can be expressed in different, but equivalent, ways. The standard choice is a constant-time hypersurface, yielding
\begin{equation*}
	Q_\xi = \int_{\mathbb R^{d-1}} d^{d-1}x\,
	j^0_\xi(x^i,t).
\end{equation*}
However, other choices are equally possible, depending on the coordinates and the geometry of the hypersurface. In the following, we will be particularly interested in null hypersurfaces. For simplicity, we begin the discussion by picking the null plane $x^+=0$; see see appendix \ref{app. conventions}. Applications to other setups will be discussed in subsection \ref{subsec. Detector algebra}. In this case, the charge takes the form
\begin{equation}\label{eq. global charge as integral of light-ray charge operator}
	Q_\xi =
	\int_{\mathbb R^{d-2}} d^{d-2}x^\perp
	\int_{-\infty}^{+\infty} dx^-\,
	j_{\xi-}(x^-,x^+=0,x^\perp).
\end{equation}
This expression makes explicit the relation between global charges and what we are calling light-ray charges: the former can be obtained by integrating the latter over the transverse directions
\begin{equation}\label{eq. def. light-ray charge operator}
	Q_\xi = \int_{\bR^{d-2}} d^{d-2}x \,\cQ_\xi(x^\perp)\,.
\end{equation}
We can thus define a class of \lr operators by the local densities appearing in \eqref{eq. global charge as integral of light-ray charge operator}:
\begin{equation*}
	\cQ_\xi(x^\perp)=\int_{-\infty}^\infty dx^-\, {j_\xi}_-(x^-,x^+=0,x^\perp)\,,
\end{equation*}
which explicitly read
\begin{equation}\label{eq. light ray operator, a definition}
	\cQ_\xi(x^\perp) = \int_{-\infty}^\infty dx^- T_{-\nu}(x^-,x^+,x^\perp)\xi^\nu(x^-,x^+,x^\perp) \Bigl\vert_{x^+=0}\,.
\end{equation}
This class of \lr operators, which we call \lr charge operators, include many \lr operators of interest. For example, in this construction the ANEC operator is determined just  by the Killing vector\footnote{In this chapter we use the terms Killing vector and conformal Killing vector interchangeably. Distinction between these will become relevant only in the next section.} $\xi_{P_-}^\mu= \delta^\mu_-$, which globally generates null translations. Explicitly this leads to
\begin{equation}\label{eq. ANEC}
	\cE(x^\perp)=\cQ_{\xi_{P_-}}(x^\perp) = \int_{-\infty}^\infty dx^- T_{--}(x^-,x^+=0,x^\perp)
\end{equation}  
and
\begin{equation*}
	\int_{\bR^{d-2}} d^{d-2}x \,\cE(x^\perp)=P_-
\end{equation*}
as also observed in \cite{Hofman:2008ar, Cordova:2018ygx}.
Given this direct connection between \lr operators and their corresponding global charges, it is thus natural to expect that the algebra of the latter puts strong constraints on the algebra of the former.

\subsection{From charge to \lr commutators}

To derive the \lr commutators we start from  the action of global charges on the stress tensor
\begin{equation}\label{eq. [Q,T]}
	i[Q_\xi, T_{\mu\nu}]= \cL_\xi T_{\mu\nu} + \ft{d-2}{d}(\nabla\cdot \xi)T_{\mu\nu}=\cU_\xi (T_{\mu\nu})\,,
\end{equation}
where on the last identity, we shorten the notation by introducing the $\cU_\xi$ action of the charge symmetry. Since we will eventually be interested in other coordinate systems, even though we will always retain flat spacetime, we write the expression explicitly in terms of covariant derivatives $\nabla_\mu$.

The algebra of the global charges is computed by contracting with a (conformal) Killing vector and integrating
\begin{equation}\label{eq. integrating [Q,T]}
	[Q_\xi,Q_{\xi'}]=\int_\Sigma dS^\mu \xi'^\nu [Q_\xi, T_{\mu\nu}]. 
\end{equation}
By Leibnitz rule, this leads to
\begin{align*}
	[Q_\xi,Q_{\xi'}]&=-i\int_\Sigma dS^\mu \cL_\xi( \xi'^\nu T_{\mu\nu}) - T_{\mu\nu}[\xi,\xi']^\nu + \ft{d-2}{d}(\nabla\cdot \xi)\xi'^\nu  T_{\mu\nu}\\
	&= i Q_{[\xi,\xi']}-i\int_\Sigma dS^\mu \cL_\xi( {j_{\xi'}}_\mu) + \ft{d-2}{d}(\nabla\cdot \xi) {j_{\xi'}}_\mu
\end{align*}
which we write as
\begin{equation}\label{eq. charge algebra with boundary}
	[Q_\xi,Q_{\xi'}]= i Q_{[\xi,\xi']}-i\int_\Sigma dS^\mu\, \cU_\xi( {j_{\xi'}}_\mu).
\end{equation}
The first term is the usual one expected from the algebra, the second is a boundary term that vanishes upon integration. We can show this by opening up the computation. The boundary can be written as the divergence of a two-form
\begin{equation}\label{eq. def of F}
	\cU_\xi( {j_{\xi'}}_\mu)  = \nabla^\rho F_{\mu\rho}\qquad\text{with}\qquad  F_{\mu\rho}= -\xi_\mu {j_{\xi'}}_\rho + \xi_\rho {j_{\xi'\,\mu}}\,.
\end{equation}
Because of the antisymmetry of $F_{\mu\rho}$, the current $\nabla^\rho F_{\mu\rho}$ is identically conserved, $\nabla^\mu\nabla^\rho F_{\mu\rho}=0$, and its integral reduces to a flux through the boundary of $\Sigma$,
\begin{equation}\label{eq. boundary contrib}
	\int_\Sigma dS^\mu\, \cU_\xi( {j_{\xi'}}_\mu) = \int_\Sigma dS^\mu \nabla^\rho F_{\mu\rho}= \oint_{\partial\Sigma} \star F\,.
\end{equation}
If $\Sigma$ is compact without boundary, e.g.\ a sphere, then $\Sigma=\partial M$ for some region $M$ and the boundary term vanishes by antisymmetry alone,
\begin{equation}\label{eq. boundary contrib compact}
	\int_\Sigma dS^\mu \nabla^\rho F_{\mu\rho}= \int_{M} d^d x \sqrt{|g|}\, \nabla^\mu\nabla^\rho F_{\mu\rho}=0\,.
\end{equation}
For non-compact $\Sigma$, as in the cases considered here, $\partial\Sigma$ is understood as the boundary at infinity and \eqref{eq. boundary contrib} vanishes for fields with the standard fall-off, thus leading to the global symmetry algebra.

While this vanishing boundary term does not play a role in the charge algebra, it can be used to gain more insights about studying the \lr charge algebra. Analogously to what we did in \eqref{eq. global charge as integral of light-ray charge operator}  and \eqref{eq. def. light-ray charge operator} we can define a \lr operator associated with the boundary terms. By specifying \eqref{eq. boundary contrib} to the light-cone coordinates we can pick the null surface associated to $x^+=0$. Explicitly
\begin{equation*}
	\int_\Sigma dS^\mu \nabla^\rho F_{\mu\rho}=\int d^{d-2}x \int dx^- \partial^\rho F_{-\rho}(x^-, x^+=0, x^\perp)\,.
\end{equation*}
Expanding the derivative and taking $$\int_{-\infty}^{\infty} dx^- \,\partial_- F_{-+}= F_{-+}(x^-,x^\perp)\Bigl\vert^{x^-=\infty}_{x^-=-\infty}=0\,,$$ gives
\begin{equation*}
	-i\int_\Sigma dS^\mu\, \cU_\xi( {j_{\xi'}}_\mu)=-i\int d^{d-2}x\int dx^- \partial^A F_{-A}(x^-,x^+=0,x^\perp)\,.
\end{equation*}
We can thus define \lr operators associated to the divergence contributions as
\begin{equation}\label{eq. boundary light-ray}
	\cH_{\xi,\xi'\,A}(x^\perp)=\int_{-\infty}^{\infty} dx^-  F_{-A}(x^-,x^+=0,x^\perp)\,.
\end{equation}
Substituting the definition of the two form \eqref{eq. def of F}, these contributions read
\begin{equation}\label{eq. boundary lightray oper explicit}
	\cH_{\xi,\xi'\,A}(x^\perp)  = \int_{-\infty}^{\infty} dx^-  \Bigl(\frac{1}{2}\xi^+ T_{A\nu}\xi'^\nu +\xi^A T_{-\nu}\xi'^\nu\Bigr)_{x^+=0}\,.
\end{equation}
Notice that these terms are uniquely fixed by the Killing vectors $\xi$ and $\xi'$ appearing in the original commutator. Moreover, in general, for $\xi^+\vert_{x^+=0}=0$ the expression closes on \lr operators.

We can thus re-write \eqref{eq. charge algebra with boundary} explicitly with the boundary expressions obtained above:
\begin{equation*}
	[Q_\xi,Q_{\xi'}]= i Q_{[\xi,\xi']}-i\int d^{d-2}x\, \partial_A \cH^A_{\xi,\xi'}(x^\perp) +i\int d^{d-2}x\, \partial_A \cH^A_{\xi',\xi}(x^\perp)\,,
\end{equation*}
where the second boundary term is the one produced by the same computation acting on the second entry of the commutator. We now proceed by rewriting the charges in terms of their densities, factorizing out the integrals over the orthogonal directions in order to obtain the local algebra. This inevitably leads to a distributional-like expression which is found to be given by
\begin{equation}\label{eq. lightray algebra}
	[\cQ_{\xi_1}(x_1^\perp)\,, \cQ_{\xi_2}(x_2^\perp)]=i\delta(x^\perp_{12}) \cQ_{[\xi_1,\xi_2]}(x^\perp_2)-i\partial_{x_2^A}\Bigl(\delta(x^\perp_{12})\cH^A_{\xi_1,\xi_2}(x_2^\perp)\Bigr)+i\partial_{x_1^A}\Bigl(\delta(x^\perp_{12})\cH^A_{\xi_2,\xi_1}(x_1^\perp)\Bigr)\,.
\end{equation}
This expression determines, up to Schwinger-type terms, the commutation relation between \lr operators associated to local densities of global charges. The first contribution is the usual term expected from closure of the charge algebra. The additional terms are associated to the boundary terms that vanishes when studying the global charge algebra. We stress that these are, crucially, fully determined just by knowledge of the Killing vectors entering in the relation. Therefore, given a couple of Killing vector, we can identify both the associated light-ray operators and their commutation relation. 
We note also that this computation is not restricted to conformal theories, it remains unchanged also for standard QFT leading to interesting connections with the detector formalism, which we will come back to later. 

It is also worth pointing out that in this procedure the usually assumed property of the commutator to be closed under the \lr transform, as in \cite{Cordova:2018ygx} is not true. Since the computations do not rely on commutator of stress-tensor components but on the fact that \lr charge operator can be seen as local densities of the global charge \eqref{eq. def. light-ray charge operator}, closure can be relaxed.

Since only symmetry arguments were used, this expression is non-perturbative. We expect that any computations in a perturbative scheme, \eg large $N$, should reproduce it where applicable. 

Lastly, another consequence of \eqref{eq. lightray algebra} is the that symmetry transformations of \lr charges can be easily obtained by simply integrating once. For example, by integrating the first entry we get
\begin{equation}\label{eq. global charge on light ray}
	[Q_{\xi_1}, \cQ_{\xi_2}(x^\perp)] = i \cQ_{[\xi_1,\xi_2]}(x^\perp)-i\partial_{x^A}\cH^A_{\xi_1,\xi_2}(x^\perp)\,.
\end{equation} 
Which is the action of the global charge on the \lr charge operators.
We see that the additional contributions are crucial in order to consistently reproduce the action of global generators on the \lr charge operators. Even if this looks like a side results, notice that it actually play a crucial role in the consistency of the theory. Even though \lr operators are non-local operators in the ambient space, they can be regarded as local operators on the orthogonal directions.

For example, in a CFT one can use it to identify how the \lr charge operators transform in the transverse manifold and classify them into primary or not. The latter can be simply investigated by looking at
\begin{equation*}
    [K_A, \cQ_{\xi}(0)] = i \cQ_{[\xi_{K_A},\xi]}(0)-i\partial_{x^A}\cH^A_{\xi_{K_A},\xi}(x^\perp)\vert_{x^\perp=0}\,.
\end{equation*}
and verify wether this vanishes or not. Similarly, for the dilatation we have
\begin{equation*}
    [D, \cQ_{\xi}(0)] = i \cQ_{[\xi_{D},\xi]}(0)-i\partial_{x^A}\cH^A_{\xi_{D},\xi}(x^\perp)\vert_{x^\perp=0}\,.
\end{equation*}
Via the explicit expression of $\cH^A_{\xi_{D},\xi}$ we can further simplify the expression. Generically we would obtain
\begin{equation*}
    [D, \cQ_{\xi}(x^\perp)] = i \cQ_{[\xi_{D},\xi]}(x^\perp)-i(d-2)\cQ_{\xi}(x^\perp)-i x^A\partial_A \cQ_\xi(x^\perp)\,.
\end{equation*}
When evaluated at the origin, this simply yields
\begin{equation*}
    [D, \cQ_{\xi}(0)] = i \cQ_{[\xi_{D},\xi]}(0)-i(d-2)\cQ_{\xi}(0)\,.
\end{equation*}
For example, for the ANEC operator introduced in \eqref{eq. ANEC}, these considerations give
\begin{equation*}
    [K_A, \cE(0)] =0 \,,\qquad [D,\cE(0)]= -i(d-1) \cE(0)\,,
\end{equation*}
which are consistent with known features of the ANEC, having \eg $\Delta_\cE=d-1$. One can thus read out the properties (primary or not with respect to the orthogonal subspace) and quantum numbers of the \lr operators just by looking at global algebra.

\subsection{Generalizations}\label{subsec Generalizations}
In some cases the assumption of $\xi^\rho$ being Killing can be relaxed. We will here briefly discuss the case n which $\xi^\rho$ is a Killing vector and $\xi'^\rho$ is not, as it will become useful later. 
\subsubsection*{Light-ray charge--\lr   commutator}
The the definition of the action of the global \eqref{eq. [Q,T]} is valid only if $\xi^\rho$ is a Killing vector. However, the integral \eqref{eq. integrating [Q,T]} is simply the definition of the action of the charge on a local operators and so $\xi'^\rho$ can be taken to not necessarily be a Killing vector. We consider this case, taking  $\xi'^\rho=v^\rho$ as a bookkeeping vector field, not necessarily satisfying a differential equation. We re-do the computations  above starting from
\begin{align*}
	[Q_\xi,Q_{v}]&=-i\int_\Sigma dS^\mu \cL_\xi( v^\nu T_{\mu\nu}) - T_{\mu\nu}[\xi,v]^\nu + \ft{d-2}{d}(\nabla\cdot \xi)v^\nu  T_{\mu\nu}\\
	&= i Q_{[\xi,v]}-i\int_\Sigma dS^\mu \cL_\xi( {j_{v}}_\mu) + \ft{d-2}{d}(\nabla\cdot \xi) {j_{v}}_\mu\,.
\end{align*}
The expression has the same form but with the crucial difference that now $j_{v}$ is not a conserved current. So when writing
\begin{equation*}
	[Q_\xi,Q_{v}]= i Q_{[\xi,v]}-i\int_\Sigma dS^\mu\, \cU_\xi( {j_{v}}_\mu) \,,
\end{equation*}
the boundary term does not vanish. We can thus split the vanishing contribution from the non-vanishing one writing
\begin{equation*}
	\cU_\xi( {j_{\xi'}}_\mu)  = \nabla^\rho F_{\mu\rho}+ \xi_\mu \nabla^\rho {j_{v}}_\rho\,,
\end{equation*}
where $F_{\mu\rho}$ is the same as above and $ \nabla^\rho {j_{v}}_\rho\neq 0$ shows how the non-conservation prevents the vanishing of the second term. 

We now see how this new contribution enters the algebra of the \lr operators. First we notice that when we take
\begin{equation*}
	\int_\Sigma dS^\mu\, \cU_\xi( {j_{v}}_\mu) = \int_\Sigma dS^\mu \left( \nabla^\rho F_{\mu\rho} +\xi_\mu \nabla^\rho {j_{v}}_\rho\right)\,,
\end{equation*}
the first term gives the very same term as before \eqref{eq. boundary lightray oper explicit}. The additional term instead is
\begin{equation*}
	\int d^{d-2}x\int dx^- \Bigl(\xi_- \nabla^\rho {j_{v}}_\rho\Bigr)\,.
\end{equation*}
We define a \lr operator associated to it
\begin{equation}\label{eq. light ray non-conservation term}
	\cA_{\xi,v}(x^\perp)= -\frac{1}{2}\int^\infty_{-\infty} dx^- \Bigl(\xi^+(x) \nabla^\rho( {v^\mu(x) T_{\mu\rho}(x)})\Bigr)_{x^+=0}\,,
\end{equation}
which provides non-conservative contributions to the algebra. Note that swapping the vectors $\xi$ and $v$ it vanishes by construction
\begin{equation*}
	\cA_{v,\xi}(x^\perp) = 0\,.
\end{equation*}

We thus find the generalization for mixed vector fields 
\begin{align}
	[\cQ_{\xi}(x_1^\perp)\,, \cQ_{v}(x_2^\perp)]=& i\delta(x^\perp_{12}) \cQ_{[\xi,v]}(x^\perp_2)-i\partial_{x_2^A}\Bigl(\delta(x^\perp_{12})\cH^A_{\xi,v}(x_2^\perp)\Bigr)+i\partial_{x_1^A}\Bigl(\delta(x^\perp_{12})\cH^A_{v,\xi}(x_1^\perp)\Bigr)\nonumber\\
	&-i\delta(x^\perp_{12})\cA_{\xi,v}(x_2^\perp)+i\delta(x^\perp_{12})\cA_{v,\xi}(x_1^\perp)\,.\label{eq. [xi,v]}
\end{align}
Which we write in an explicitly antisymmetric manner. 
There is a particularity of the additional terms. Note that if we have given a set of \lr charge operators whose Killing vectors are all such that $\xi^+=0$ or $\xi^+\propto (x^+)^n$, for some $n$, then $\cA_{\xi,v}$ automatically vanish. In these cases, we can add any new \lr operators which  will then satisfy the commutation relations as if they had come from a standard Killing vector, \eqref{eq. lightray algebra} when taken with the \lr charge operators.
Clearly in such cases one has still to show that the set of operators closes into an algebra, but this reasoning gives an  example on how to produce richer algebras by adding other \lr operators not necessarily related to global charges.

\subsubsection*{Light-ray--\lr  commutator}
We conclude with a final generalization of the commutation relation for all those cases in which we consider \lr operator built from vectors which are not Killing, but which can be written as linear combinations of Killing vectors
\begin{equation}\label{eq. vector expanded on killing}
    v^\rho(x) = \sum_i \alpha_i(x^\perp) \xi^\rho_i(x)\,,
\end{equation}
with the coefficients $ \alpha_i(x^\perp) $ smooth generic functions on the sphere and $i$ labeling  the (conformal) Killing vectors. Notice that the expression also holds by adding a dependence on $x^+$ which, however, always drops out as we framed the discussion around the light-sheet specified by $x^+=0$.
We still call this $v$, but notice the difference with the previous discussion. Previously, $v$ was a generic non-Killing vector. Here, instead, we are restricting to a specific class of vector which while being not Killing their are related to the Killing vectors by the linear combination above.
Linearity, simply leads to
\begin{equation*}
    \cQ_v(x^\perp)=\sum_i \alpha_i(x^\perp) \cQ_{\xi_i}(x^\perp)\,.
\end{equation*}
We can now study the commutator relation between the \lr operators built out two such vector, $v$ and $w$,
\begin{equation*}
    [\cQ_v(x_1^\perp),\cQ_w(x_2^\perp)]=\sum_{ij} \alpha_i(x_1^\perp)\beta(x_2^\perp)[ \cQ_{\xi_i}(x_1^\perp), \cQ_{\xi_j}(x_2^\perp)]\,.
\end{equation*}
The expression can be evaluated explicitly simply by taking \eqref{eq. lightray algebra}. Exploiting the (conformal) Killing equation for $\xi_i$ and the properties of the delta function we obtain
\begin{align}
	[\cQ_{v}(x_1^\perp)\,, \cQ_{w}(x_2^\perp)]=& i\delta(x^\perp_{12}) \cQ_{[v,w]}(x^\perp_2)-i\partial_{x_2^A}\Bigl(\delta(x^\perp_{12})\cH^A_{v,w}(x_2^\perp)\Bigr)+i\partial_{x_1^A}\Bigl(\delta(x^\perp_{12})\cH^A_{w,v}(x_1^\perp)\Bigr)\nonumber\\
	&-i\delta(x^\perp_{12})\cA_{v,w}(x_2^\perp)+i\delta(x^\perp_{12})\cA_{w,v}(x_1^\perp)\,,\label{eq. [v,w]}
\end{align}
where the non-conservative term $\cA_{w,v}(x)$ is defined just as in \eqref{eq. light ray non-conservation term}.
Rather interestingly we find again the same-looking expression as that obtained in \eqref{eq. [xi,v]} where this time, the two non-conservative terms are in general non-vanishing. However, the same discussion as that presented after \eqref{eq. [xi,v]} applies.

\subsection{Detector algebra}\label{subsec. Detector algebra}
An interesting extension of the considerations above is to (conformal) collider operators. These can be thought as calorimeter at null infinity and are modeled by \lr operators. An example is again the ANEC operator which, in this context, has the expression
\begin{equation*}
	\cE(y)=\lim_{r\rightarrow \infty} r^{d-2}\int_{-\infty}^{\infty} du T_{uu}(u,r,y). 
\end{equation*}
Here we adopted Bondi coordinates with  radius $r=\sqrt{x^i x_i}$, retarded coordinate $u=t-r$ and angular coordinates $y^A$ in stereographic projection, see appendix \ref{app. bondi} for further details. It is in this set up that we will apply the technology developed above to light-ray operators.

This time we consider a hyper-surface at constant $r \rightarrow \infty$ which leads to
\begin{equation*}
	\star j_\xi = \frac{1}{(d-1)!}\sqrt{|g|}\epsilon_{r\,\nu_1 ...\, \nu_{d-1}}\, j_\xi^r(x)\, dx^{\nu_{1}}\wedge ... \wedge dx^{\nu_{d-1}}\,,
\end{equation*} 
with\footnote{Where we defined $\epsilon_{ur ...} =+1$}
\begin{equation*}
	\epsilon_{r\,\nu_1 ...\, \nu_{d-1}}\tilde\epsilon^{\,\nu_1 ...\, \nu_{d-1}} =-(d-1)! \,.
\end{equation*}
We thus find a conserved charge given by
\begin{equation*}
	Q_\xi = -\lim_{r\rightarrow \infty}r^{d-2}\int d\Omega_{d-2}\int_{-\infty}^\infty du \, j^r_{\xi}(u,r,y_\perp)\,,
\end{equation*}
where we absorbed an $r$-independent part of the square root of the metric determinant in the measure. We will mostly adopt stereographic coordinates for the orthogonal directions, but an equivalent discussion can be developed in  spherical coordinates. Explicitly
\begin{equation*}
	d\Omega_{d-2}= \frac{2^{d-2}}{(1+|y|^2)^{d-2}}d^{d-2}y\,.
\end{equation*}
Lowering the index we find the \lr operators\footnote{In principle we should also consider $j_r$. However, with the bounds on the large-$r$ scalings we find below, this contribution is subleading and vanishes in the limit considered as it scales as $j_r\sim \cO(r^{-d})$ at most.}
\begin{equation}\label{eq. lightray op in bondi}
	\cQ_\xi = \lim_{r\rightarrow \infty}r^{d-2}\int_{-\infty}^\infty du \, j_{\xi\, u}(u,r,y_\perp)\,,
\end{equation}
such that
\begin{equation*}
	Q_\xi = \int d\Omega_{d-2}\, \cQ_\xi \,.
\end{equation*}
In this set-up, there are some some simplification due to the large $r$ limit. To find them we write \eqref{eq. lightray op in bondi}explicitly
\begin{equation*}
	\cQ_\xi = \lim_{r\rightarrow \infty}r^{d-2}\int_{-\infty}^\infty du \, \xi^u T_{uu} + \xi^r T_{ur} + \xi^A T_{uA}
\end{equation*}
and use the fall-off properties of the stress tensor. We can expect, for example if $\xi^r$ scales as $\cO(r)$ (as it happens for most of the cases), due to the scaling $T_{ur}\sim r^{-d}$, the second term can be dropped. In general, we can demand that overall the contributions must scale at most as $\cO(r^0)$, so that the limit yields a non-divergent contribution. 
In order for the light-ray operator to be finite, we impose some bounds on the maximum scaling of the Killing vectors. The component $\xi^r$ must scale at most as $\cO(r^2)$, and similarly, the scalings $T_{uu}\sim T_{uA}\sim r^{-(d-2)}$ fix that $\xi^u\sim\xi^A\sim \cO(r^0)$.

We now follow the same discussion as in subsection \ref{subsec. Light-ray operators as local charges} to identify the commutation relations, paying due attention to the boundary contributions. We write \eqref{eq. lightray algebra} in the suitable coordinates
\begin{equation*}
	\int_\Sigma dS^\mu \nabla^\rho F_{\mu\rho}=\lim_{r\rightarrow \infty}r^{d-2}\int d\Omega_{d-2} \int du \nabla^\rho F_{u\rho}\,.
\end{equation*}
By opening up the computation and using the fall-off properties of the stress-tensor, see appendix \ref{app. Decaying properties of the stress tensor}, we obtain again a definition for the \lr boundary operator which reads
\begin{equation}\label{eq. lightray boundary bondi}
	\cF_{A}^{\xi_1,\xi_2}(y)=\lim_{r\rightarrow \infty}r^{d-4} \int du F_{uA}(u,r,y)\,,
\end{equation}
with the two-form explicitly given by
\begin{equation*}
	F^{\xi_1,\xi_2}_{uA}=(\xi_1^u + \xi_1^r) T_{A \rho}\xi_2^\rho + r^2 \gamma_{AB} \xi_1^B T_{u\rho}\xi_2^\rho\,.
\end{equation*}
Note the different power of the radial coefficient in \eqref{eq. lightray boundary bondi}. In short, this appears from rewriting the covariant derivative of the metric in Bondi coordinates in terms of that on the sphere; for the detailed computation see appendix \ref{app. Details on the boundary contributions in Bondi coordinate}. 

The final expression for the algebra of \lr charge operators in Bondi coordinates is\footnote{Here $\hat{\delta}(y_{12})$ is defined so that $\int d\Omega_{d-2} \hat{\delta}(y_{12})=1$}
\begin{equation}\label{eq. light-ray operator algebra in bondi}
	[\cQ_{\xi_1}(y_1)\,, \cQ_{\xi_2}(y_2)]=i\hat{\delta}(y_{12}) \cQ_{[\xi_1,\xi_2]}(y_2)-i D^A_{y_2}(\hat{\delta}(y_{12}) \cF^{\xi_1,\xi_2}_{A}(y_2))  + i D^A_{y_1}(\hat{\delta}(y_{12}) \cF^{\xi_2,\xi_1}_{A}(y_1) )\,,
\end{equation}
with $D^A$ the covariant derivative on the sphere $S^{d-2}$.
The expression above has an analogous structure to \eqref{eq. lightray algebra}, where the transverse derivative acts on the boundary terms. The main difference is that its explicit expression changes since it is defined now on the celestial sphere.
Its transformations are given by
\begin{equation*}
	[Q_{\xi_1}\,, \cQ_{\xi_2}(y_2)] = i \cQ_{[\xi_1,\xi_2]}(y_2) - i D^A_{y_2} \left(  \cF^{\xi_1,\xi_2}_{A}(y_2) \right)
\end{equation*}
and, integrating one last time, reproduces the global charge commutation relations
\begin{equation*}
	[Q_{\xi_1}\,, Q_{\xi_2}] = i Q_{[\xi_1,\xi_2]} \,,
\end{equation*}
as expected.

\excursus{Details on the computation above}{
	We integrate over $d\Omega_{d-2}^{(1)}=d^{d-2}y_1 \sqrt{\gamma}$ \eqref{eq. light-ray operator algebra in bondi}. Besides the first term, which just integrates, the second one evaluates to
	\begin{equation*}
		\int d^{d-2}y_1 \sqrt{\gamma}D_2^A (\frac{\delta}{\sqrt{\gamma}}F_A(y_2))
	\end{equation*}
	which by the distributive property and $D_2^A \delta = \partial_2^A \delta=-\partial_1^A \delta$ gives the finite transformation term of above
	On the other hand 
	\begin{equation*}
		\int d^{d-2}y_1 \sqrt{\gamma(y_1)}D_1^A (\frac{\delta}{\sqrt{\gamma(y_1)}}F_A(y_1))
	\end{equation*}
	we can recall the identity $\sqrt{g}\nabla_\rho V^\rho = \partial_\rho(\sqrt{g}V^\rho)$. Substituting and opening up the computations leads to a vanishing contribution.
}

\section{Applications}\label{sec. applications}
We now present some applications for the commutation relation of the \lr charge operators \eqref{eq. lightray algebra} and \eqref{eq. light-ray operator algebra in bondi}.

\subsection{A Lorentzian subalgebra of \lr operators}\label{subsec. lorentzian subalgebra}

Consider the subalgebra generated by the Killing vectors associated to the translations along the line $P_-$, the boosts that acts on the light-sheet $M_{01}$, and the orthogonal translations $P_A$, specified by the Killing vectors
\begin{equation}\label{eq. killing vectors cordova-shao}
	\xi^\rho_{P_-}=\delta^\rho_-\,,\qquad \xi^\rho_{P_A}=\delta^\rho_A\quad \text{and}\quad \xi^\rho_{P_{M_{01}}}=-x^+\delta^\rho_+ + x^- \delta^\rho_-\,.
\end{equation}
These are particularly interesting as they represent a closed subalgebra of the conformal algebra. Looking at the Lie derivatives, the only non vanishing relation is
\begin{equation}\label{eq. algebra 1}
	[\xi_{P_-},\xi_{M_{01}}]^\rho=\xi_{P_-}^\rho.
\end{equation}
Hence, most of the contributions regarding the light-ray charges will come precisely from boundary terms.

We can now define the \lr charge operators associated to those. We have already introduced the ANEC in \eqref{eq. ANEC}, which we rewrite here for clarity
\begin{equation}\label{eq. anec}
	\cQ_{\xi_{P_-}}=\cE(x_{\perp})=\int_{-\infty}^\infty dx^- T_{--}(x^-,x^+=0,x^\perp)\,
\end{equation}
and we also take 
\begin{equation}\label{eq. k and n}
	\cK(x_{\perp})=\int_{-\infty}^\infty dx^- x^- T_{--}(x^-,x^+=0,x^\perp)\quad\text{and }\quad \cN_A(x_{\perp})=\int_{-\infty}^\infty dx^- T_{-A}(x^-,x^+=0,x^\perp)\,,
\end{equation}
which are associated to $\cQ_{\xi_{M_{01}}}$ and $\cQ_{\xi_{P_A}}$ respectively.

Starting from \eqref{eq. algebra 1}, we have
\begin{equation*}
	[\cE(x^\perp_1),\cK(x^\perp_2)]= i \delta(x_{12}^\perp)\cE(x_2^\perp)\,,
\end{equation*}
as 
\begin{equation*}
	\cH^A_{\xi_{P_-},\xi_{M_{01}}}=0\,,\qquad \cH^A_{\xi_{M_{01}},\xi_{P_-}}=0\,.
\end{equation*}
Moving to same-operator relations, we find
\begin{equation*}
	[\cE(x^\perp_1),\cE(x^\perp_2)]=0\,,\qquad [\cK(x^\perp_1),\cK(x^\perp_2)]=0\,,
\end{equation*}
where we recover the expected relation for the ANEC and a similar one for $\cK$.

We can now look at the commutation of these operator with $\cN^A(x^\perp)$. First with the ANEC, the algebra of the Killing vector vanishes and only a boundary term survives
\begin{equation*}
	\cH_{\xi_{P_A},\xi_{P_-}}^B(x_2^\perp)= \delta_A^B \cE(x_2^\perp)\,,\qquad \cH_{\xi_{P_-},\xi_{P_A}}^B=0\,,
\end{equation*}
which leads to
\begin{equation*}
	[\cN_A(x^\perp_1), \cE(x^\perp_2)]=-i\partial_{x^{\perp A}_2}\Bigl( \delta(x^\perp_{12})\cE(x^\perp_2)\Bigr)\,.
\end{equation*}
The discussion is similar for the computation of 
\begin{equation*}
	[\cN_A(x^\perp_1), \cK(x^\perp_2)]=-i\partial_{x^{\perp A}_2}\Bigl( \delta(x^\perp_{12})\cK(x^\perp_2)\Bigr)\,.
\end{equation*}
Indeed, in this case the Lie bracket vanishes while
\begin{equation*}
	F_{-B}^{\xi_{P_A},\xi_{P_-}}=\delta_B^A\, x^- T_{--}\,\qquad  F_{-B}^{\xi_{P_-},\xi_{P_A}}=0\,,
\end{equation*}
which lead to the boundary term
\begin{equation*}
	\cH_{\xi_{P_A},\xi_{M_{01}}}^B(x_2^\perp)=\delta_A^B \cK(x_2^\perp)\,,\qquad \cH_{\xi_{M_{01}},\xi_{P_A}}^B(x_1^\perp)=0\,.
\end{equation*}
We thus see that the only non-vanishing term is $\cH_{\xi_{P_A},\xi_{M_{01}}}^B(x_2^\perp) = \delta_A^B \cK(x_2^\perp)$.

Lastly, we need to compute the commutation relation for two $\cN^A$, thus closing the algebra. This case has a richer example of boundary term contributions, as both are non-vanishing
\begin{equation*}
	\cH_{\xi_{P_A},\xi_{P_B}}^C (x_2^\perp)= \delta^C_A \cN_B(x_2^\perp)\,,\qquad \cH_{\xi_{P_B},\xi_{P_A}}^C (x_1^\perp)= \delta^C_B \cN_A(x_1^\perp)\,,
\end{equation*}
hence
\begin{equation*}
	[\cN_A(x_1^\perp),\cN_B(x_2^\perp)]=-i \partial^{(2)}_A\Bigl(\delta(x_1^\perp-x_2^\perp) \cN_B(x_2^\perp)\Bigr)+i\partial_B^{(1)} \Bigl( \delta(x_1^\perp-x_2^\perp)\cN_A(x_1^\perp)\Bigr)\,,
\end{equation*}
which upon using identities involving the delta function\footnote{such as $\partial_{x_2^A}\delta(x_{12}^\perp)=-\partial_{x_1^A}\delta(x_{12}^\perp)$ and $\partial_{x_1^B}( \delta(x_{12}^\perp)\cN_A(x_1^\perp))=\partial_{x_1^B}( \delta(x_{12}^\perp)\cN_A(x_2^\perp))$} we get recover the results found in \cite{Cordova:2018ygx, Besken:2020snx}, but here no assumption on their structure had to be used. 
When smeared against test function, this algebra leads to the $d$-dimensional BMS algebra, \cite{Cordova:2016emh}; see subsection \ref{subsec. BMS algebra}.

\subsection{$SL(2,\bR)$ \lr algebra}\label{subsec. sl(2,R) algebra}

A lot of attention \cite{Belin:2020lsr,Casini:2017roe} has been devoted to generalizations of the ANEC operators of the form
\begin{equation*}
	\cE_f (x^+, x^\perp)= \int_{-\infty}^\infty dx^- f(x^-)T_{--}(x)
\end{equation*}
and the study of the corresponding stress-tensor commutation relations \cite{Besken:2020snx, Huang:2020ycs}.
Among these, we specialize to the surface $x^+=0$, as before, and we consider 
\begin{equation*}
	f(x^-)=\{1,\, x^-,\, (x^-)^2\}\,.
\end{equation*}
In these condition, we obtain the ANEC and $\cK(x_\perp)$, as above. On the contrary, the last one, \ie $(x^-)^2$, in not related to any global charge.  However, as discussed section \ref{subsec Generalizations}, we can still study commutators of operators which are not related to global symmetries. 

Define
\begin{equation*}
	\xi_{{-1}}^\mu =\xi_{P_-}^\mu\,,\qquad \xi_0^\mu= \xi_{M_{01}}^\mu\,,\qquad \xi_{1}^\mu = \delta^\mu_- (x^-)^2\,,
\end{equation*}
so that
\begin{equation}\label{eq. witt lightray}
	\cL_m(x^\perp) = \int dx^- \xi_{{m}}^\nu T_{-\nu}(x^-,x^\perp)\Bigr\vert_{x^+=0}\,.
\end{equation}
These satisfy the algebra
\begin{equation}\label{eq. sl2R algebra}
	[\cL_m,\cL_n]= -i\delta(x_{12}^\perp)(m-n)\cL_{m+n}(x_2^\perp)\,,
\end{equation}
which follows from the fact that all of the vectors that define the \lr operators have
\begin{equation*}
	\xi^+(x)=0\qquad \xi^A(x) = 0\,.
\end{equation*}
These conditions automatically lead to the vanishing of the boundary terms \eqref{eq. boundary lightray oper explicit} and \eqref{eq. light ray non-conservation term}. Moreover, notice that $\xi_1$ can be interpreted as a component of the \lr operator associated to $K_+$. As such, it is of the form of \eqref{eq. vector expanded on killing}
\begin{equation*}
	\xi^\rho_{K_+}=x^- x^\rho +x^2 \delta^\rho_+ = \xi_1^\rho -2x^A \xi_{M_{+A}}^\rho - (x^\perp)^2\xi_{P_+}^\rho\,.
\end{equation*}
thus also the commutator of its \lr operator with himself can be computed. See also subsection \ref{subsec. conformal BMS algebra}.

Notice that, in principle, by these symmetry considerations we can fix only the universal part of the algebra. In order to discuss the appearance of additional contributions to the \rhs one must use other methods, such as quantum number matching conditions and unitarity bounds. As it would deviate from our main discussion, we leave the full analysis to the section \ref{app. Constraining the allowed terms}, presenting here just the main results.

Under mild assumptions on the possible terms that can appear, \eg \lr operators built out of scalars or symmetric traceless spin primary operators, we find that the algebra is exact up to $d\leq6$. Hence, no additional terms appear in  \eqref{eq. sl2R algebra}.

These commutation relations were also discussed in \cite{Belin:2020lsr} from explicit calculations in the $d=4$ free theory and in holographic large $N$ CFTs. Here we see that it follows from purely symmetry considerations. As such, it hold also beyond the free theories and hold generically in theories with these symmetries.

\subsection{BMS algebra}\label{subsec. BMS algebra}
Here we further discuss the connection between \lr operators to the BMS algebra. Above we saw how it can be obtained from the \lr operators associated to \eqref{eq. killing vectors cordova-shao} and smearing them over the orthogonal directions, \cite{Cordova:2018ygx}. For later purposes, here we present how the BMS algebra can be obtained from the commutation relation in the Bondi coordinates. This setup is better suited for the generalization to the conformal BMS algebra later on.

First, we related the global charge to different coordinates by a simple coordinate transformation. The Killing vectors in Bondi coordinates are obtained from those in light-cone coordinates through the coordinate transformation
\begin{equation*}
	\xi^\rho_{\text{Bondi}}
	=
	\frac{\partial x'^\rho}{\partial x^\sigma}
	\xi^\sigma_{\text{l.c.}}\,,
\end{equation*}
with $x'^\mu$ the Bondi coordinate.
In the following, we label the Killing vectors by their corresponding global generators, without explicitly specifying the coordinate system. Whether their components are expressed in Bondi or light-cone coordinates will be clear from the context. The translation along the null coordinate \(u\) is obtained from the light-cone time translation as
\begin{equation*}
	\xi^\rho_{P_u}
	=
	\frac{\partial x'^\rho}{\partial x^\sigma}
	\xi^\sigma_{P_0}
	=
	\frac{\partial u}{\partial t}\delta^\rho_u
	=
	\delta^\rho_u\,,
\end{equation*}
which simply reproduce the ANEC in these coordinates
\begin{equation*}
    \cE(y) = \lim_{r\rightarrow \infty}r^{d-2} \int du\, T_{uu}(u,r,y)\,.
\end{equation*}
A natural generalization is to define operators by smearing over the sphere against a smooth test function $f(y)$. This leads to the super-translations
\begin{equation}\label{supertranslations}
    \cT[f]=\int d\Omega_{d-2}\, f(y)\cE(y)
\end{equation}
for which the ANEC is just the particular case $f(y)=1$. These, in general, do not represent globally conserved currents.

Consider the Bondi Killing vector associated to boosts in the $01$ plane. Again, by transforming, we get
\begin{equation}\label{eq. 01 boosts in bondi}
	\xi^\rho_\cM = \frac{\partial x'^\rho}{\partial x^\sigma}\xi^\sigma_{M_{01}} =\Bigl( u \frac{1-\vert y\vert^2}{1+\vert y\vert^2}\,, -(u+r)\frac{1-\vert y\vert^2}{1+\vert y\vert^2}\,, (1+\frac{u}{r})y^A \Bigr)^\rho\,,
\end{equation}
in the new coordinates. Interestingly, it can be reassembled in a compact way using that $y^A$ satisfies
\begin{equation*}
	D_A y^A = (d-2)\frac{1-\vert y\vert^2}{1+\vert y\vert^2}\,,
\end{equation*}
together with
\begin{equation*}
	D^A (D_C y^C) =\gamma^{AB}D_B (D_C y^C)=-(d-2)y^A\,,
\end{equation*}
with $D_A$ being the covariant derivative on the sphere. 
We can then write 
\begin{equation}\label{eq. killing vector with superrot}
	\xi^\rho_\cR  =\Bigl( \frac{1}{d-2} u D_A Y^A\,, -(u+r)\frac{1}{d-2} D_A Y^A\,, Y^A-\frac{u}{r(d-2)} D^A (D_C Y^C)  \Bigr)^\rho\,,
\end{equation}
where, specializing for $Y^A(y)=y^A$ we obtain back the previous Killing vector. The discussion, however, generalizes to other (conformal) Killing vector on the sphere $Y^A(y)$.

In the large $r$ limit \eqref{eq. 01 boosts in bondi} it gives the \lr charge operator
\begin{equation}\label{eq. r lightray}
	\cR(y)=\lim_{r\rightarrow\infty}r^{d-2}\int du \Bigl( \frac{1}{d-2} u D_A y^A T_{uu}  +y^A T_{uA}\Bigr)
\end{equation}
associated to the boosts in Bondi coordinates. As mentioned above, it an be extended to other Killing vector by taking $Y^A(y)$, \ie (conformal) Killing vector on the sphere; see \ref{App. Conformal Killing vectors on the sphere}. By \eqref{eq. killing vector with superrot} we thus find a family of \lr charge operators
\begin{equation*}
	\cR(Y^A)=\lim_{r\rightarrow\infty}r^{d-2}\int du \Bigl( \frac{1}{d-2} u D_A Y^A T_{uu}  +Y^A T_{uA}\Bigr),
\end{equation*}
parametrized by the $Y^A$ and for which \eqref{eq. r lightray} is now a particular case.

We can also consider and operator obtained by smearing. Contrary to the flat orthogonal space case, in this case we do not need to introduce additional function. The smearing is understood just as a standard integration over the sphere. We thus define the smeared operator
\begin{equation*}
	\cR[Y^A]=\lim_{r\rightarrow\infty}r^{d-2}\int d\Omega_{d-2}\int du \Bigl( \frac{1}{d-2} u D_A Y^A T_{uu}  +Y^A T_{uA}\Bigr)\,.
\end{equation*}
We distinguish the two types of operators by the notation of round and square brackets.\\

We can now use the \lr commutation relation of \eqref{eq. light-ray operator algebra in bondi} to identify the algebra for these operators. First, since the ANEC commutes with itself, the same will hold for the super-translation operator. This is also expected from the fact that these indeed should be generalization of translations. Hence, we have
\begin{equation}\label{eq. supertranslations comm}
    [\cT[f_1],\cT[f_2]]=0.
\end{equation}

Next, consider the mixed commutation relations between super-translations and super-rotations. Starting from the \lr commutator
\begin{equation}\label{eq. [r,e] lightray algebra}
	[R(Y^A(y_1)),\cE(y_2)]=-i\frac{\psi(y_2)}{d-2}\hat{\delta}(y_{12})\cE(y_2)-i D_{y_2}^A\Bigl(\gamma_{AB}\hat{\delta}(y_{12})Y^B(y_2)\cE(y_2)\Bigr)\,,
\end{equation}
where $\psi(y)= D_A Y^A(y)$. 
We smear the expression against the ANEC operator on the sphere, obtaining 
\begin{equation*}
	[R(Y^A(y)),\cT[f]]=-i\frac{\psi(y)f(y)}{d-2}\cE(y)+i Y^A(y)\partial_A f(y)\cE(y)\,.
\end{equation*}
By integrating on angular part we obtain
\begin{equation}\label{eq. [R,T]}
	[\cT[f],R[Y]]  =i \cT[f']\,,\qquad f'= \frac{\psi(y)f(y)}{d-2}-Y^A(y)\partial_A f(y)\,.
\end{equation}

Lastly are the commutators involving only rotations. We thus compute the \lr relation \eqref{eq. light-ray operator algebra in bondi}, starting from the Lie derivative
\begin{equation*}
	[\xi_{\cR_1},\xi_{\cR_2}]^\mu = \Bigl(\frac{u\,\psi_{[1,2]}}{d-2},0,[Y_1,Y_2]^A\Bigr)^\mu\,,
\end{equation*}
where we defined $\psi_{[1,2]}= D_A [Y_1, Y_2]^A$ and we took relevant dominant contributions in the large-$r$. The boundary terms are specified by the two-form components
\begin{equation*}
	F^{\xi_1,\xi_2}_{uA}=\frac{u\,\psi_1}{d-2}\Bigl(T_{Au}\frac{u\,\psi_2}{d-2}+ T_{AB}Y^B_2\Bigr) + r^2 \gamma_{AB} Y_1^B \Bigl(T_{uu}\frac{u\,\psi_2}{d-2} + T_{uC}Y_2^C\Bigr)\,.
\end{equation*}
At large $r$, we see than that the second term is the only one surviving,  as it scale as $\cO(r^{2-d})$. In the limit we find 
\begin{equation*}
	\cF_{A}^{\xi_1,\xi_2}(y_2)=Y_{1A} (y_2)\cR(Y_2(y_2))\,,
\end{equation*}
leading to
\begin{multline}\label{eq. [r,r] light-ray algebra}
    [\cR(Y_1),\cR(Y_2)]= i\hat\delta(y_{12})\cR([Y_1,Y_2])\\-i D^{(2)}_{A}\Bigl(\hat\delta(y_{12})Y^{A}_1 (y_2)\cR(Y_2(y_2))\Bigr)+i D^{(1)}_{A}\Bigl(\hat\delta(y_{12})Y^{A}_2 (y_1)\cR(Y_1(y_1))\Bigr)\,.
\end{multline}
Equations \eqref{eq. [r,e] lightray algebra} and \eqref{eq. [r,r] light-ray algebra} are the non-trivial commutators of this algebra of \lr operators.

To conclude this discussion we look at the algebra of the smeared operators. This simply corresponds to integration along the angles. This eliminates the boundary contributions resulting in
\begin{equation}\label{eq. superrotation comm}
	[\cR[Y_1],\cR[Y_2]]=i\cR[[Y_1,Y_2]] 
\end{equation}
which, corresponds to the algebra of rotations. Overall \eqref{eq. supertranslations comm}, \eqref{eq. [R,T]} and \eqref{eq. superrotation comm} define the $d$-dimensional BMS algebra.

\subsection{Generalized BMS-\lr operators algebra}\label{subsec. Generalized BMS algebra}
Motivated by the results of \cite{Cordova:2018ygx} where a generalized BMS was obtained, we now argue how the \lr charge operator above can be extended from operators defined by the Killing vectors $Y^A$ to arbitrary smooth vector on the sphere $V^A$, hence to diffeomorphism. Notice, in fact, that the naive replacement of $Y^A\rightarrow V^A$ cannot be justified by the argument presented in section \ref{subsec. Detector algebra} since for generic vectors the \lr operator
\begin{equation}\label{eq. RV}
    	\cR(V^A)=\lim_{r\rightarrow\infty}r^{d-2}\int du \Bigl( \frac{1}{d-2} u D_A V^A T_{uu}  +V^A T_{uA}\Bigr)
\end{equation}
is not associated to any global charge, \ie $\cR[V^A]$ is not a conserved global charge. Instead, this \lr operator is more naturally related to asymptotic symmetries. In fact it is built from the leading contribution in the large-$r$ expansion of the Killing vector associated to the asymptotic analysis; see \eg \cite{Donnay:2020fof}. 

In order to get around this issue we consider a generic expansion of the smooth vector in a span of (conformal) Killing vector on the sphere. Consistently with the notation of the previous subsection, we thus label the (conformal) Killing vector by a collective index $\{i\}$ so that $Y^A_{\{i\}}= \{\xi_i^A,\xi_{ij}^A\}$ with $\xi_i^A$ and $\xi_{ij}^A$ the  vector defined in appendix \ref{App. Conformal Killing vectors on the sphere}. With this notation a generic smooth vector on the sphere can be expanded as
\begin{equation*}
    V^A = \sum_{\{i\}} c_{\{i\}}(y) Y^A_{\{i\}}(y)
\end{equation*}
and the divergence term as
\begin{equation*}
    D_AV^A = \sum_{\{i\}} c_{\{i\}}(y) D_A Y^A_{\{i\}}\,.
\end{equation*}
For a full discussion and motivation see appendix \ref{app. From conformal Killing to diffeomorphism}. These expressions allows us to rewrite the \eqref{eq. RV} as an expansion over the \lr charge operators defined in the previous section
\begin{equation*}
    \cR(V^A)=\sum_{\{i\}} c_{\{i\}}(y) \cR(Y^A_{\{i\}})\,.
\end{equation*}
We can thus exploit linearity and some properties of this expansion, such as \eqref{eq. second term vanishing}, to extend all the previous results to arbitrary diffeomorphism on the sphere. We thus find the BMS-\lr operators algebra which explicitly reads
\begin{equation*}
	[R(V^A(y_1)),\cE(y_2)]=-i\frac{\psi_V(y_2)}{d-2}\hat{\delta}(y_{12})\cE(y_2)-i D_{y_2}^A\Bigl(\gamma_{AB}\hat{\delta}(y_{12})V^B(y_2)\cE(y_2)\Bigr)\,,
\end{equation*}
where $\psi_V = D\cdot V$, 
and
\begin{equation*}
    [\cR(V_1),\cR(V_2)]= i\hat\delta(y_{12})\cR([V_1,V_2])-i\Bigl[D^{(2)}_{A}\Bigl(\hat\delta(y_{12})V^{A}_1 (y_2)\cR(V_2(y_2))\Bigr)- 1\leftrightarrow 2\Bigr]\,.
\end{equation*}
The interesting outcome of this analysis is that \lr operator built from smooth vector on the sphere satisfy exactly the same algebra as those built by the (conformal) Killing vector. Moreover, we find that the expression do not receive extra contributions, \eg the $\cA(y)$, which would be, in principle, expected by the fact that $V^A$ is not Killing. Moreover, additional contributions cannot be included in a unitary CFT and hence the algebra is exact in any $d$; see later discussion in section \ref{app. Constraining the allowed terms}.

We conclude then simply by writing down the smeared algebra which, similarly to the previous one, now reads
\begin{align*}
        [\cT[f],\cT[g]]&=0\,,\\
    	[\cT[f],R[V]] &=i \cT[f']\,\qquad f'= \frac{\psi_V(y)f(y)}{d-2}-V^A(y)\partial_A f(y)\,,\\
        [\cR[V_1],\cR[V_2]]&=i\cR[V']\,\qquad V'^A = [V_1,V_2]^A\,,
\end{align*}
thus forming the generalized BMS algebra of Diff$(S^{d-2})\ltimes C^\infty(S^{d-2})$, \cite{Campiglia:2014yka}.

\subsection{Extensions to the generalized BMS-\lr operators algebra}\label{subsec. conformal BMS algebra}
In the previous section we showed that the generalized BMS algebra as found in \cite{Cordova:2018ygx} follows from purely symmetry considerations together with the choice of Bondi gauge. The result followed by simply applying the general formula for commutation relations \ref{subsec. Light-ray operators as local charges}. Up to now the full conformal group has played little role.\footnote{The role of conformal symmetry is mostly that of ruling out additional terms which can appear in the commutator relation. See for explicit examples \cite{Cordova:2018ygx}.} In fact, the \lr operators \eqref{eq. anec} and the \eqref{eq. k and n} can be defined just by exploiting the Poincaré symmetry group. In this section we are thus interested on an a possible enhancement of the algebra above when conformal charges are also taken into account.


\subsubsection{Adding dilatations}

We start by adding the dilatation to the algebra. In Bondi coordinates it is given by
\begin{equation}\label{eq. D killing}
    \xi_D^\rho= (u,r,{\bf 0 })^\rho\,.
\end{equation}
In the same language as before, we introduce the \lr operator
\begin{equation*}
    \cD(y) = \lim_{r\rightarrow \infty}r^{d-2} \int du\, u T_{uu}(u,r,y).
\end{equation*}
Using the now familiar commutation relations, we find
\begin{equation}\label{eq. [D, anec]}
    [\cD(y_1),\cE(y_2)]=-i \hat{\delta}(y_{12})\cE(y_2)\,,\qquad  [\cD(y_1),\cD(y_2)]=0\,,
\end{equation}
\begin{equation}
    [\cD(y_1),\cR(V(y_2))] = i D_A(\hat{\delta}(y_{12})V^A\cD(y_2))\,,
\end{equation}
which extends the \lr charge algebra of \eqref{eq. [r,e] lightray algebra} and \eqref{eq. [r,r] light-ray algebra}.

Upon smearing, we obtain the additional relations that extend the generalized BMS algebra
\begin{equation*}
    [\cD[f],\cT[g]]=-i \cT[f']\,,\qquad f' = f\, g
\end{equation*}
and
\begin{equation*}
    [\cD[f],\cR[V^A]] = -i \cD[f']\,,\qquad f'=V^A D_Af.
\end{equation*}
For completeness, we rewrite the full smeared algebra
\begin{align*}
        [\cT[f],\cT[g]]&=0\,,\\
    	[\cT[f],R[V]] &=i \cT[f']\,,\qquad f'= \frac{\psi_V(y)f(y)}{d-2}-V^A(y)\partial_A f(y)\,,\\
        [\cR[V_1],\cR[V_2]]&=i\cR[V']\,,\qquad V'^A = [V_1,V_2]^A\,,\\
        [\cT[g]],\cD[f]&=i \cT[f']\,,\qquad f' = f\, g\,,\\
        [\cR[V^A],\cD[f]] &= i \cD[f']\,,\qquad f'=V^A D_Af\,,
\end{align*}
which matches the algebra identified in \cite{Donnay:2020fof} found by looking at the asymptotic symmetries. Here we obtained it by smearing the local \lr charge algebra. As we will argue later, this algebra is actually exact in all $d$; see section \ref{app. Constraining the allowed terms}.

\subsubsection{The $\sl(2,\bR)$-extension}
Motivated by the reasoning of subsection \ref{subsec. sl(2,R) algebra}, we now investigate further extension of the algebra obtained above. In this regard, it would seem natural to include also the timelike special conformal transformation on null infinity, generated by the conformal Killing vector field
\begin{equation*}
     \xi_{K_u}^\rho = \big(u^2,\, 2r(u+r),\, {\bf 0 }\big)^\rho \,,
\end{equation*}
which gives the global charge
\begin{equation*}
    K_u = \lim_{r\rightarrow \infty}r^{d-2}\int d\Omega_{d-2} \int du\, \Bigl(u^2 T_{uu}(u,r,y)+ 2r(u+r)T_{ur}(u,r,y)\Bigr) \,.
\end{equation*}
It turns out, however, that the associated \lr charge operator leads to an algebra that does not close. Practically, the reason is trace down to the fact that the radial component, \ie $ \xi_{K_u}^r\sim \cO(r^2)$, produces a contribution in the boundary term
\begin{equation*}
    \cF^{\xi_{K_u}\xi}_A = \lim_{r\rightarrow\infty}r^{d-4}\int du\, 2r^2 T_{A\rho}\xi^\rho\,,
\end{equation*}
which, for generic $\xi$, is in general not subleading in the large-$r$ limit. So, for example, in looking the commutation relation with the superrotations, thus specializing $\xi= \xi_\cR$, this contribution gives a term proportional to $T_{AB}Y^B$, which does not close on \lr charge operators. Notice that also for the other \lr charges this first term is present, but it is found to be always subleading. 

So, as in the case presented in subsection \ref{subsec. sl(2,R) algebra}, we introduce
\begin{equation*}
     \xi_{S}^\rho = \big(u^2,\, 0,\, {\bf 0 }\big)^\rho \,.
\end{equation*}
Indeed, even if it is not a Killing vector, we can still include it in the algebra by the same reasoning of subsection \ref{subsec Generalizations}. In particular, notice that the non-conservation of the associated current is given by
\begin{equation*}
    \nabla\cdot j_{\xi_S}= - 2 u T_{ur}\,,
\end{equation*}
which scales as $\cO(r^{-d})$. Now, since all the other Killing vectors considered in the discussion have $\xi^u\sim \cO(r^0)$ and $\xi^r\sim O(r)$ at most, the additional contribution $\cA_{\xi,\xi_S}(y)$, with $\xi$ whatever Killing vector in the algebra considered here, \ie $\xi_D,\xi_{P_-},\xi_\cR$ or $\xi_S$, just vanishes.

We can thus define the \lr operator 
\begin{equation*}
    \cS(y) = \lim_{r\rightarrow \infty}r^{d-2} \int du\, u^2 T_{uu}(u,r,y)\,,
\end{equation*}
and, again using \eqref{eq. light-ray operator algebra in bondi}, we evaluate the algebra generated by
\begin{equation*}
    \{\cE(y), \cR(y), \cD(y), \cS(y)\}\,.
\end{equation*}
The detailed computations are very much analogous to the ones carried out in the previous sections, so we jump straight to the result
\begin{align*}
    [\cS(y_1),\cE(y_2)]&=-2i\,\hat{\delta}(y_{12})\,\cD(y_2)\,, && [\cS(y_1),\cD(y_2)]=-i\,\hat{\delta}(y_{12})\,\cS(y_2)\,,
\end{align*}
\begin{equation*}
    [\cS(y_1),\cR(Y(y_2))]=-\frac{i\psi(y_2)}{d-2}\hat{\delta}(y_{12})\cS(y_2)+iD_A(Y^A(y_1)\cS(y_1)\hat{\delta}(y_{12}))\,.
\end{equation*}
Note that the  set of \lr operators $\{\cE(y), \cD(y), \cS(y)\}$ forms a $\sl(2,\bR)$ subalgebra of the full algebra discussed above; and we can identify them with $\{\cL_{-1}(y), \cL_0(y), \cL_1(y)\}$ respectively.\footnote{This is very similar to the discussion in subsection \ref{subsec. sl(2,R) algebra}. The main difference is that here we treat $\xi_S$ as an exact Killing vector of $\cI^+$. Thus, we do not add any non-conservation term, like \eqref{eq. light ray non-conservation term}, which in principle would be needed if we were to look at the algebra away from $\cI^+$. } This allow us to identify the $\sl(2,\bR)$-extension to the generalized BMS-\lr operator algebra which compactly reads
\begin{align*}
	[\cL_m(y_1),\cL_n(y_2)]&= -i\hat{\delta}(y_{12})(m-n)\cL_{m+n}(y_2)\,,\\
    [\cR(Y^A(y_1)),\cL_n(y_2)]&= i\,n \frac{\psi}{d-2}\hat{\delta}(y_{12})\cL_n(y_2)-iD_A(\hat{\delta}(y_{12})Y^A(y_2) \cL_n(y_2))\,,\\
    [\cR(Y_1),\cR(Y_2)]&= i\hat\delta(y_{12})\cR([Y_1,Y_2])-i\Bigl[D^{(2)}_{A}\Bigl(\hat\delta(y_{12})Y^{A}_1 (y_2)\cR(Y_2(y_2))\Bigr)- 1\leftrightarrow 2\Bigr]\,.
\end{align*}
By defining the smearing operators as 
\begin{equation*}
    \cL_m[f]= \lim_{r\rightarrow \infty}r^{d-2}\int d\Omega_{d-2} f(y)\int du\, u^{m+1} T_{uu}\,,
\end{equation*}
we obtain an algebra on $\cI^+$. In particular the $\cL_n[y]$, with $f(y)$ smooth-function on the sphere, generate the $\sl(2,\bR)$, while $\cR[Y]$, with $Y^A$ smooth-vectors on the sphere, are the generator of the diffeomorphisms. Explicitly the algebra reads 
\begin{align*}
    [\cL_m[f]],\cL_n[g]]&=-i(m-n) \cL_{n+m}[f']\,,&& f' = f\, g\,,\\
    [\cR[Y],\cL_n[f]]&=i  \cL_n[f']\,,\qquad &&f' =n \frac{f\,\psi}{d-2}+Y^AD_A f\,,\\
    [\cR[Y_1],\cR[Y_2]]&=i\cR[Y']\,,\qquad &&Y'^A = [Y_1,Y_2]^A\,.
\end{align*}

\subsubsection{Adding Witt \lr operators}
We now consider the case discussed in \cite{Belin:2020lsr}, in general dimensions and with the generalizations presented in the previous subsection, \ie adding the superrotations, within the framework developed so far. Let us then introduce
\begin{equation*}
     v_{k}^\rho = \big(u^{k+1},\, 0,\, {\bf 0 }\big)^\rho \,.
\end{equation*}
These are particularly interesting to study because represent a particular subset of vectors which preserve the $\cI^+$ geometry. We stress however that for $k\geq1$ these are not global Killing vectors and for $k\geq2$ they are not even on the form of \eqref{eq. vector expanded on killing}. As we are about to see, this will therefore crucially restrict the regimes of applications our commutation relation prescription. 

The \lr associated to these vectors are
\begin{equation}\label{eq. witt light ray}
    \cL_k(y)= \lim_{r\rightarrow \infty}r^{d-2} \int du\, u^{k+1} T_{uu}(u,r,y)\,,
\end{equation}
where the $k=-1,0,1$ give the previous $\mathfrak{sl}(2,\mathbb R)$ algebra, while the $k\geq2$ are new. However, not all \eqref{eq. witt light ray} have a convergent integral; only finitely many $\cL_k$ light-ray operators can be included without further specifying a regulator. 
By looking at the large $u$ limit, we can see that the energy component of the stress tensor decays as $T_{uu}\sim r^{-(d-2)} u^{-(d+2)}$; see \eqref{eq. tuu limit}. Thus, from \eqref{eq. witt light ray}, we conclude that the only \lr allowed are those with
\begin{equation*}
   -1\leq k\leq d-1\,.
\end{equation*}
By exploiting the discussion of section \ref{sec. Light-ray commutation relations} we find the universal part for the commutators
\begin{align*}
	[\cL_k(y_1),\cL_l(y_2)]&= -i\hat{\delta}(y_{12})(k-l)\cL_{k+l}(y_2)\,,\qquad\qquad\,\,\,\,\,\, k\in\{-1,0\} \text{ and }\, -1\leq l\leq d-1\,,\\
    [\cR(Y^A(y_1)),\cL_k(y_2)]&= i\,k \frac{\psi_Y}{d-2}\hat{\delta}(y_{12})\cL_k(y_2)-iD_A(\hat{\delta}(y_{12})Y^A(y_2) \cL_k(y_2))\,, \qquad -1\leq k \leq d-1\,,\\
    [\cR(Y_1),\cR(Y_2)]&= i\hat\delta(y_{12})\cR([Y_1,Y_2])-i \Bigl[D^{(2)}_{A}\Bigl(\hat\delta(y_{12})Y^{A}_1 (y_2)\cR(Y_2(y_2))\Bigr)- 1\leftrightarrow 2\Bigr]
\end{align*}
and also $k=l=1$, on the first one.
As anticipated, note that not all the commutators can be constrained via the methods developed so far. Indeed, the only ones that are constrained by symmetry are those where we have either two light-ray charge operators or one \lr charge and one \lr operator. When we consider two $\cL_k$ which are not related to global charge, the prescription cannot be exploited.\footnote{The only exception is $[\cL_1,\cL_1]$ whose global part, as argue in the previous section it, can be actually fixed.}
Interestingly, by setting $d=4$ and excluding the rotations from the discussion, we find agreement with the analysis presented in \cite{Belin:2020lsr} where, indeed, the only relations that closes on light-ray operators, obtained by free-field computation, are those accounted in the expressions above \ie $k\in\{-1,0\} $ and $ -1\leq l\leq d-1$ (and also $k=l=1$); see \cite{Belin:2020lsr}.

Lastly, note that this is consistent with the fact that the only finite-dimensional truncation of the Witt sector that closes under commutation is the previously mentioned $\mathfrak{sl}(2,\mathbb R)$, giving the three-dimensional \lr subalgebra. 
Indeed, the Witt algebra  cannot be considered for a finite set of generator (if not the three-dimensional one). In fact, the $\cL_k$ and $\cL_l$ commutator produces $\cL_{k+l}$ which may fall outside the set of convergent operators allowed.
Therefore, one  has to restrict to the three-dimensional subalgebra generated by $\cL_{-1},\cL_0,\cL_1$.

\section{Constraining the allowed terms}\label{app. Constraining the allowed terms}
While the discussion developed so far allows us to identify the universal contributions expected in the commutation relations, it does not rule out the appearance of other additional. In principle, one could add infinity many others which just vanish upon integrating.

In this section, we thus identify some unitarity bounds that help in ruling out most of these. We stress, however, that this reasoning rely heavily on the requirement that we are looking at CFTs. For standard QFTs, even if \eqref{eq. lightray algebra} still holds because it follows from symmetry considerations, and hence it is universal, the appearance of other terms cannot be excluded in general.

In order to constraint the possible terms we proceed as in \cite{Cordova:2018ygx} exploiting the unitarity bounds of CFT. 
First of all, we consider the case in which all the operators appearing in the commutation relations are \lr operators. This can be argued invoking closure under the light-transform, as in \cite{Cordova:2018ygx}, or by the observation that \lr operators kill the vacuum hence, by consistency, we must require that all the extra terms that would appear on the \rhs of the \eqref{eq. lightray algebra} also kill the vacuum. The most natural assumption is thus that all the commutators close on \lr operators. 

In light-cone coordinates there are natural quantum numbers that allows to describe \lr operators:  the scaling dimension, the boost charge, and the orthogonal spin. The last two arise from the decomposition of the quadratic Casimir of the Lorentz group in $d$ dimensions
\begin{equation*}
    C_2 = \frac{1}{2}M_{\mu\nu}M^{\mu\nu}= \frac{1}{2}M_{AB}M^{AB}-4 M_{-+}^2-2\sum_{A=1}^{d-2}\{M_{-A},\,M_{+A}\}\,.
\end{equation*}
We then define
\begin{equation*}
    C_s= \frac{1}{2}M_{AB}M^{AB}\,,\qquad  B = -4 M_{-+}^2\,,
\end{equation*}
where the former labels the spin in the orthogonal directions and the latter counts the boost charge. In particular, notice that for a generic vector one has
\begin{equation*}
    [B, V_-] = V_- \,,\qquad [B,V_+]=-V_+\,,
\end{equation*}
so, on generic tensor structure, the boost charge counts the difference in the $-$ and $+$ components.

As anticipated, in order to bound the allowed contributions we want to use the twist bound, \ie any local symmetric traceless rank-$J$ operator of a unitary CFT must satisfy
\begin{equation*}
    \tau=\Delta-J \geq d-2\,.
\end{equation*}
The first obstruction to a direct application of this bound is given by the non-locality of the \lr operators. However, we can get around this issue by noticing that the difference
\begin{equation*}
    \kappa = \Delta- b-s = \tau^\parallel -s
\end{equation*}
is the same for both the \lr operator and the operator from which it is built from.
Consider explicitly
\begin{equation}\label{eq. generic additional term}
    \cO_{(b,s)}(x^\perp) = \int dx^- (x^-)^p O_{(\lambda,s) }(x^-,x^\perp)\vert_{x^+=0}\,,
\end{equation}
with $b= -1-p+\lambda$ and $O_{(\lambda,s) }(x)$ a local primary operator specified by the boost charge $\lambda$ and orthogonal spin $s$.
In these cases $x^-$ do not contribute to the collinear twist, $\tau^\perp$, as it lowers the conformal dimension and the boost charge by one unit. 

We thus have found a way to connect the collinear twist of the \lr operator to that of the local operator. This allows us to apply the unitarity constraint that CFT puts on local operators also to the non-local \lr operators.
The unitarity bound, however, is stated in terms of the standard twist rather than the collinear one. We thus have to find a way to exploit the bound when only the boost charge and the orthogonal spin are known. We thus need a relation between the full spin and the quantum numbers we can easily extract, \ie the boost and the orthogonal spin.
To find such relation, the easiest way is going through the index-free notation, where we contract a generic operator $O_{\mu_1\dots \mu_J}$ with the polarization vectors $z^\mu$ (with $z^2=0$). This allows us to define
\begin{equation*}
    O(x,z) = z^{\mu_1}\dots z^{\mu_J}O_{\mu_1\dots \mu_J}(x)\,.
\end{equation*}
Homogeneity allows to obtain the spin
\begin{equation*}
    O(x,\alpha z) = \al^J O(x,z)\,.
\end{equation*}
If we then consider a particular operator with $O_{+\dots +-\dots-A_1 \dots A_s}$, with $n_+$, $n_-$ and $s$ the number of $+$, $-$ and orthogonal indices correspondingly, we simply find
\begin{equation*}
    J = 2 n_+ + b +s \implies J \geq b+s\,.
\end{equation*}
This ultimately implies that if we define
\begin{equation}
    \kappa= \Delta - b-s\,,
\end{equation}
we get
\begin{equation*}
    \kappa\geq \tau\geq d-2 \implies \kappa\geq d-2\,.
\end{equation*}
So the unitarity bound holds also when dealing with only $b$ and $s$. 

We can now exploit the bound to constraint the number of terms which may appear in the expansion of the commutator. In particular we can consider terms like
\begin{equation}
    [\cQ_{A_1,\dots A_{s}}, \cQ'_{B_1,\dots , B_{s'}}] \supset I^{\quad \quad C_1\dots C_n D_1 \dots D_s}_{A_1\dots B_{s'}}\cX_{C_1\dots C_s}\partial_{  D_1}\dots \partial_{D_n}\delta^{(d-2)}(x_{12}^\perp)\,.
\end{equation}
where we assume the \lr operators $\cX$ to be built as in \eqref{eq. generic additional term}. The assumption excludes primaries in mixed-symmetry representations, which exist for $d\geq 4$, and the continuous-spin \lr operators appearing in the \lr OPE \cite{Kravchuk:2018htv,Kologlu:2019mfz}. Both restrictions are also made in \cite{Cordova:2018ygx}, through the closure assumption and the twist bound for symmetric traceless operators. Here, however, they are needed only to exclude additional terms, since the universal part follows from symmetry and locality alone.

Matching left and right quantum numbers we have
\begin{equation*}
    \Delta_{\cX}= \Delta_{\cQ} + \Delta_{\cQ'} - (d-2) -n\,,\qquad b_{\cX}=b_{\cQ}+b_{\cQ'}\,.
\end{equation*}
We thus define 
\begin{equation*}
    \kappa_\cX = \tau^\parallel_{\cQ}+\tau_{\cQ'}^\parallel-s_\cX -(d-2)-n \,,
\end{equation*}
which then leads to a bound for the allowed numbers of derivatives, and hence terms, that can appear in the commutator
\begin{equation}\label{eq. bound for spin operators}
    n\leq \tau^\parallel_{\cQ}+\tau_{\cQ'}^\parallel-2(d-2)-s_\cX\,.
\end{equation}
Note that for all those cases in which $\tau^\parallel_{\cQ}+\tau_{\cQ'}^\parallel=2(d-2)$, the bound is fully saturated and
\begin{equation*}
    n\leq -s_X \implies n=0\,, s_X=0\,.
\end{equation*}
Generic contributions with these quantum numbers are excluded by antisymmery and the only ones allowed are those presented in section \ref{sec. Light-ray commutation relations} where the antisymmetry is accounted by the explicit dependence on the Lie derivative.  

A different condition holds, instead, when we consider \lr operators built from scalar fields. In that case we would have
\begin{equation*}
    J=0\implies  s=0\,,\lambda = 0\,,
\end{equation*}
which therefore simply leads to
\begin{equation*}
    \tau^\parallel = \Delta_O\geq\frac{d-2}{2}\,,
\end{equation*}
by unitarity. The bound is saturated by free scalar fields. We thus obtain
\begin{equation*}
    n\leq \tau^\parallel_\cQ + \tau^\parallel_{\cQ'}-\frac{3}{2}(d-2)\,.
\end{equation*}
To be allowed note that we also need to require
\begin{equation}\label{eq. boosts bound for scalars}
    b_\cX= -1-p= b_{\cQ}+b_{\cQ'}\implies b_{\cQ}+b_{\cQ'}\leq -1\,.
\end{equation}

\subsection{Application to the $\sl(2,\bR)$ \lr algebra}
We now apply this discussion identify which terms which could appear in the algebras discussed in the previous sections that are not covered by the \lr charge algebra analysis.
We begin by the $\sl(2,\bR)$ algebra discussed in \ref{subsec. sl(2,R) algebra}. For simplicity we first collect the charges in table \ref{tab. Ln quantum numbers}. Since some of these have been already covered in \cite{Cordova:2018ygx}, we focus on the new ones which are, in particular, all those involving $\cL_1$.

\begin{table}[h]
	\centering
	\begin{tabular}{|l | c c | c|}
		\hline
		$\cL_n$ & $\Delta$ & $b$ & $\tau^\parallel$\\
		\hline
		$\cL_{-1}$          & $d-1$   & $\phantom{-}1$  & $d-2$ \\
	    $\cL_{0}$      & $d-2$   & $\phantom{-}0$ & $d-2$ \\
		  $\cL_{1}$      & $d-3$   & $-1$           &  $d-2$ \\
		\hline
	\end{tabular}
	\caption{Quantum numbers for the $\sl(2,\bR)$ \lr operators}
	\label{tab. Ln quantum numbers}
\end{table}

We can start by 
\begin{equation*}
    [\cL_1,\cL_{-1}]\,.
\end{equation*}
The bound \eqref{eq. bound for spin operators} simply leads to 
\begin{equation*}
    n\leq -s_X \implies n=0\,, s_X=0\,.
\end{equation*}
A generic term is therefore prohibited by the antisymmetry of the commutator and only those in \eqref{eq. sl2R algebra} are allowed. Moreover, also scalars are excluded because of \eqref{eq. boosts bound for scalars} is not satisfied. So the commutator is actually exact in any $d$.
A similar discussion concerns also with
\begin{equation*}
    [\cL_1,\cL_{0}]\,\qquad [\cL_1,\cL_{1}]\,.
\end{equation*}
In particular, for both of them no non-scalar \lr operator is admitted. However, in these cases, the bound \eqref{eq. boosts bound for scalars} leave room for possible contributions. We thus have that
\begin{equation*}
    n\leq\frac{d-2}{2}\,,\qquad n\neq 0 \,,
\end{equation*}
where, as discussed above, we removed the $n=0$ since the only contribution allowed by antisymmetry is that we already accounted for in  \eqref{eq. sl2R algebra}. 
Moreover, given that $n$ must be even (only contractions of derivatives are allowed in scalar commutators) we have that the algebra is exact for $d<6$. 
However, by explicit computation of the allowed terms, the bound can be made even sharper. Indeed, by looking at the $d=6$, one finds that the scalar \lr operators either diverge, so they are excluded from the spectrum of allowed operators, or they identically vanish; see appendix \ref{app. The scalar contributions}. Therefore, the bound can be actually extended to $d=6$. Note that a similar conclusion can be reached if one assumes that the only operators which can appear in the additional terms are those in the stress-tensor OPE. This would automatically remove free scars and hence making the bound sharper right from the outset.
From $d=7$ on, additional contributions cannot be excluded by this discussion alone. Hence, the algebra of \eqref{eq. sl2R algebra} provides only the universal part and the presence or not of other operators must be assessed by other means.

At last, we consider the commutator
\begin{equation*}
    [\cL_0,\cL_{-1}]\,.
\end{equation*}
Again, we find $n\leq -s_X$, so no \lr operators with spins are allowed and neither scalar ones as $b_{\cL_0}+b_{\cL_1}>-1$. So the commutator is exact.

\subsection{Applications to the algebras in Bondi coordinates}
We extend the discussion presented above also for the Bondi setup, constraining the detector algebras discussed in the previous section. The analysis follows similar arguments to those presented above. However, we must first note that in this setup what we call scaling dimension and what we call collinear boost are actually associated to different Killing vectors, essentially they are swapped. This is ultimately a consequence of the way we foliated spacetime. Consider for example the dilatation Killing vector in Bondi coordinate \eqref{eq. D killing}. We can see that in the large-$r$ limit has it the same structure of $\xi^\rho_{M_{01}}$ in the light-sheet considered. In order to produce scalings on the sphere, the Killing vector would have needed $y^A\partial_A$ which is found instead in the large-$r$ limit of $\xi_\cM^\rho$; see \eqref{eq. 01 boosts in bondi}.

We can thus label the operators by the quantum numbers as before. In order to extract them, we simply integrate the local expression involving $\cD(y)$ and $\cR(y)$.\footnote{Note the dependence of the \lr operator $\cR$ on $Y^A=y^A$. This, as explained above, is just taking the \lr charge operator associated to $\xi_\cM$.}
As an example consider the ANEC in Bondi coordinates and the relations \eqref{eq. [r,e] lightray algebra} and \eqref{eq. [D, anec]}. By smearing over the sphere and evaluating at $y=0$, we get
\begin{equation*}
    [D,\cE(0)]=-i\cE(0)\,,\qquad  [R,\cE(0)]=-i(d-1) \cE(0)\,,
\end{equation*}
where we simply called
\begin{equation*}
    R= \int  d\Omega_{d-2} \cR(y)\,.
\end{equation*}
As one may expect, the quantum numbers match the flat space analogues of $\cE(x^\perp)$. By applying this procedure, we can read out all the quantum number of the \lr operators that appear in the previous section. Again, we collect them in table \ref{tab. Ln quantum numbers 2}.

\begin{table}[h]
	\centering
	\begin{tabular}{|l | c c| c|}
		\hline
		$\,$ & $\Delta$ & $b$ & $\tau^\parallel$\\
		\hline
		$\cE(y)$          & $d-1$   & $ 1$  & $d-2$ \\
	    $\cD(y)$      & $d-2$   & $0$ & $d-2$ \\
		  $\cS(y)$      & $d-3$   & $-1$           & $d-2$ \\
        $\cR(y)$      & $d-2$   & $0$           & $d-2$ \\
		\hline
	\end{tabular}
	\caption{Quantum numbers for the \lr operators in Bondi.}
	\label{tab. Ln quantum numbers 2}
\end{table}

Now, we can proceed with the constraining procedure. Note that the first three \lr operators of table \ref{tab. Ln quantum numbers 2} match those of table \ref{tab. Ln quantum numbers} as expected. So, for all the $\sl(2,\bR)$ subalgebras that appear in section \ref{sec. applications} we can draw the same conclusion as for the flat coordinate case. Thus, for example, all these algebras are exact for $d\leq6$.

Moreover, for the extended algebras discussed in subsection \ref{subsec. conformal BMS algebra}, \ie that formed with $\{\cE,\cD,\cR \}$, are exact for all $d$. This simply follows from the fact that all the operators considered have collinear twist $\tau^\parallel=d-2$ and $b\geq0$. We thus find that, by \eqref{eq. bound for spin operators} and \eqref{eq. boosts bound for scalars}, no additional operator are allowed to appear. On the other hand, in extending to include also $\cS$, thus obtaining the $\sl(2,\bR)$-extension of the generalized BMS-\lr algebra, one cannot rule out, in general, all the terms. However, we find again that for $d\leq 6$ the algebra is exact.

\subsection*{Acknowledgments}
This work was financed in part by the São Paulo Research Foundation (FAPESP), Brasil, Process Number 2024/12765-6 and CNPq under grant 303408/2024-3. RGP is grateful to the ICTP for support during the final stages of this work and for the stimulating environment in which it was completed.

\appendix
\section{Conventions}\label{app. conventions}
We collect in the following the convention used in the main text.

\subsection{Conventions on the lightcone coordinates}
We briefly recall the light-cone coordinates as a mean to fix the convention discussed in the main article. 
We pick the metric $\eta=\diag(-1,1,1,...,1)$ so that in light ray coordinates we have
\begin{equation*}
	x^+ = x^0 + x^1\qquad x^- = x^0-x^1\,,
\end{equation*}
having metric
\begin{equation*}
	ds^2 = -dx^+ dx^- + dx^A dx^A = \eta_{\mu\nu}dx^\mu dx^\nu\,.
\end{equation*}
We recall that, by this definitions generic vectors and forms acquire a numerical factor when raised and lowered the light components
\begin{equation*}
	V^+ = g^{+-}V_- =-2V_-\qquad V_+ = g_{+-}V^- =-\frac{1}{2}V^-\,.
\end{equation*}
Moreover
\begin{equation*}
	\partial_\nu V^\nu = -2\partial_+ V_- - 2\partial_- V_++\partial_A V_A\,.
\end{equation*}
So, for example, we also have
\begin{equation*}
	\xi_{M_{-+}}^\rho=x_-\delta^\rho_+ - x_+ \delta^\rho_- = -\ft{1}{2}x^+\delta^\rho_+ +\ft{1}{2} x^- \delta^\rho_- = \ft{1}{2}\xi_{M_{01}}^\rho\,.
\end{equation*}
Similarly, we also have
\begin{equation*}
	\xi^\rho_{K_+}=x^- x^\rho +x^2 \delta^\rho_+\,,\qquad \xi^\rho_{K_-}=x^+ x^\rho +x^2 \delta^\rho_-\,.
\end{equation*}

\subsection{CFT$_d$ algebra and Killing vectors}
We fix our convention starting from the conformal algebra:
\begin{align*}
	&[M_{\mu\nu},M_{\rho\sigma}]=-i(\eta_{\mu\rho}M_{\nu\sigma}+\eta_{\nu\sigma}M_{\mu\rho}-\eta_{\nu\rho}M_{\mu\sigma}-\eta_{\mu\sigma}M_{\nu\rho}),\\
	&[M_{\mu\nu},P_\rho]=i\eta_{\nu\rho}P_{\mu}-i\eta_{\mu\rho}P_{\nu},\\
	&[M_{\mu\nu},K_\rho]=i\eta_{\nu\rho}K_{\mu}-i\eta_{\mu\rho}K_{\nu},\\
	&[P_\mu,K_\nu] = -2i\eta_{\mu\nu}D+2i M_{\mu\nu},\\
	&[D,P^\mu]=-iP^\mu,\qquad [D,K^\mu]=iK^\mu\,.
\end{align*}
from which, by exponentiation we generate the transformations. We can then easily connect with the Killing vectors and with the differential representation of the generators. In this regard, we recall that, in the Heisenberg picture, the active transformations on the fields are given by
\begin{equation*}
	U^\dagger_{Q} \,O(x)\, U_Q = R_Q[\,O( e^{-\xi_Q \partial}x)]\,,
\end{equation*}
where $U_Q= e^{i Q}$ with $Q$ is one of the generator of the algebra contracted with the proper parameter, \eg $a^\mu P_\mu$, which provides the element of the group. Expanding one obtains
\begin{equation*}
	i[Q,O(x)]=\xi_Q \partial O(x) +\Sigma_Q O(x)\,.
\end{equation*}

We can thus define the differential operator representation for the generator in terms of the Killing vectors by
\begin{equation*}
	\hat{Q}_{\xi_Q}= -i \xi_Q \cdot \partial
\end{equation*}
or, equivalently,
\begin{equation*}
	\xi_Q^\rho = i \hat{Q}_{\xi_Q}[ x^\rho ]\,.
\end{equation*}
where $\hat{Q}_{\xi_Q}[ \,.\,]$ represent the action of the differential operator. One can thus check that the $\hat{Q}_{\xi_Q}$ satisfy an equivalent algebra as the one provided in the main text for the charges\footnote{Given, schematically, $[Q,O]=\hat{Q} O$, the minus sign follows from the double action of the charges which produce an inverted order action of the differential operators $[{Q}_2,[{Q}_1,O]]=\hat{Q}_1\hat{Q}_2 O$ . The expression above is hence simply a consequence of the Jacobi identity.}
\begin{equation*}
	[\hat{Q}_{\xi_{Q_1}},\hat{Q}_{\xi_{Q_2}}]=-i \hat{Q}_{[\xi_{Q_1},\xi_{Q_2}]}\,.
\end{equation*}
One can thus check that the set
\begin{align*}
	\hat{P}_\mu &= -i\partial_\mu\,,\\
	\hat{D} &= -i x^\mu\partial_\mu\,,\\
	\hat{M}_{\mu\nu} &= -i(x_\mu\partial_\nu- x_\nu\partial_\mu)\,,\\
	\hat{K}_\mu &= i(2 x_\mu x\cdot \partial - x^2 \partial_\mu)\,,
\end{align*}
satisfies the algebra above for the differential operators while, for the Killing vectors we have
\begin{align*}
	P_\mu &:\quad \xi^\rho_{P_\mu}= \delta^\rho_{\mu}\,,\\
	D &:\quad \xi_D^\rho= x^\rho\,, \\
	M_{\mu\nu} &: \xi^\rho_{M_{\mu\nu}}=x_\mu \delta_\nu^\rho- x_\nu \delta_\mu^\rho\,,\\
	K_\mu &: \xi^\rho_{K_\mu} = -2 x_\mu x^\rho +x^2 \delta^\rho_\mu\,,
\end{align*} 
dealing with the Lie derivative, one can show that all of these satisfy the conformal algebra above. For example, by taking $\xi^\rho_D$ and $\xi^\rho_{P_\mu}$ we have
\begin{equation*}
	[\xi_D, \xi_{P_\mu}]^\rho = -\xi^\rho_{P_\mu}\,,
\end{equation*}
which simply yields the commutator of the charges
\begin{equation*}
	[D,P_\mu]= -i P_\mu
\end{equation*}
and vice versa.

\subsection{Bondi coordinates}\label{app. bondi}
Here we briefly summarize the different setups that link the light-ray operators in the literature. First we start by the flat Minkowski metric in  $\bR^{1,d-1}$
\begin{equation*}
	ds^2 =-{dt}^2 + dx^i dx_i\,.
\end{equation*}
This is mapped to the light-cone coordinates by $x^\pm = t \pm x^{d-1}$ and $x^A$ with $A=1,2,..., d-2$ so that
\begin{equation*}
	ds_{lc}^2 = -dx^+ dx^- + dx^A dx_A\,,
\end{equation*}
so we frame over orthogonal $\bR^{d-2}$ surfaces, $A=1,...,d-2$. Lastly, we can also pick the Bondi gauge, where the metric
\begin{equation*}
	ds^2 =-{du}^2 -2 du dr + r^{2}ds_{\cS^{d-2}}\,,
\end{equation*}
which for our purposes, will be better written in stereographic coordinates
\begin{align*}
	x^0 &= u+r\,,\\
	x^A &= r \frac{2 y^A}{\vert y\vert^2+1}=r \,n^A\,,\\
	x^{d-1} &= r \frac{1-\vert y\vert^2}{1+\vert y\vert^2}= r n^{d-1}\,,
\end{align*}
where, for later convenience, we introduced the unit normalized vector $\vec{n}\in\bR^{d-1}$. This is the vector that realizes the embedding of the sphere in $\bR^{d-1}$. As such, we have that
\begin{equation}\label{eq. star star}
    D_A n^i D_B n^j \,\delta_{ij}= \gamma_{AB}\,.
\end{equation}
We can thus write the metric in Bondi coordinate 
\begin{equation*}
	ds^2 =-{du}^2 -2 du dr + \frac{4r^{2}}{(1+\vert y\vert^2)^2} dy^A dy^A\,,
\end{equation*}
or, more compactly
\begin{equation*}
	ds^2 =-{du}^2 -2 du dr + r^2 \gamma_{AB} dy^A dy^B\,.
\end{equation*}
The inverse map is given by
\begin{align*}
	u &= t- r\,,\\
	r^2 &= x^A x^A + (x^{d-1})^2\,,\\
	y^A &= \frac{x^A}{r+ x^{d+1}}= \frac{x^A}{\sqrt{x^A x^A + (x^{d+1})^2}+ x^{d+1}}\,.
\end{align*}
For the stereographic part we can define the Levi-Civita connection 
\begin{equation*}
	\Gamma^M_{NR} = -\frac{2}{1+|y|^2}\Bigl(\delta^M_R y_N + \delta^M_N y_R-\delta_{NR}y^M\Bigr)\,,
\end{equation*}
so we can define the covariant derivative on the sphere by
\begin{equation*}
	D_M v^N = \partial_M v^N + \Gamma^N_{MR} v^R\,.
\end{equation*}
For later convenience, we also present here some relations involving the unit vector $\vec{n}$. First, from the unit condition $n_i n^i=1$ we find, just by acting with the covariant derivative, that
\begin{equation}\label{eq. star}
    \sum_{i} n_i D_A n_i = 0\,.
\end{equation}
Now, by combining \eqref{eq. star} and \eqref{eq. star star} we get
\begin{equation}\label{eq. star star star} 
    \sum_{i}n_i D_A D_B n_i = -\gamma_{AB}\,.
\end{equation}
Lastly, from the equation above, since $1= n_i n^i$, we can simply multiply by it the \rhs and collect the contribution
\begin{equation*}
    \sum_i n_i \left(D_AD_Bn^i+\gamma_{AB}n^i\right)= 0\implies D_AD_Bn^i=-\gamma_{AB}n^i\,,
\end{equation*}
which then leads to
\begin{equation*}
    D^2 n^i = -(d-2) n^i\,.
\end{equation*}

\subsection{Conformal Killing vectors on the sphere}\label{App. Conformal Killing vectors on the sphere}
In this setup, we can now introduce the (conformal) Killing vectors of the sphere which are obtained by the (conformal) Killing equation. Specifically, we have
\begin{equation*}
    \xi^A_{ij}= n_i D^A n_j -n_j D^A n_i \qquad \text{s.t.} \qquad \cL_{ \xi^A_{ij}}\gamma_{AB} = 0\,,
\end{equation*}
which gives the $\frac{(d-1)(d-2)}{2}$ generators of the $SO(d-1)$ rotations on the sphere. To those, we can add the conformal Killing vectors
\begin{align*}
    \xi^A_i = -D^A n_i \qquad \text{s.t.} \qquad \cL_{ \xi^A_{ij}}\gamma_{AB}  = 2 \gamma_{AB}  n_i\,,
\end{align*}
where the last expression simply gives the conformal Killing equation upon noticing that
\begin{equation*}
    D_A \xi_i^A = -D^2 n_i = (d-2) n_i\,.
\end{equation*}
These $d-1$ vectors add to the previous ones for a total of $\frac{d(d-1)}{2}$, thus matching the dimensionality expected from the $SO(d-1,1)$ Euclidean conformal group on the $S^{d-2}$ sphere.
Notice that the rotations satisfy the relation
\begin{equation}\label{eq. killing sum to metric}
    \sum_{i<j} \xi^A_{ij}\xi^B_{ij}= \gamma^{AB}\,,
\end{equation}
which simply follows from \eqref{eq. star} and \eqref{eq. star star}.

\section{Boundary contributions in Bondi coordinate}\label{app. Details on the boundary contributions in Bondi coordinate}
In this subsection we collects some details on the computations to obtain the \lr boundary contributions of the commutation relations in Bondi coordinates. 
Again we start from
\begin{equation*}
	\int_\Sigma dS^\mu \nabla^\rho F_{\mu\rho}=\lim_{r\rightarrow \infty}r^{d-2}\int d\Omega_{d-2} \int du \nabla^\rho F_{u\rho} \,.
\end{equation*}
 This setup is slightly different than the light-cone case since here we must take into account the different system of coordinate, which therefore produces more involved relations. Explicitly, expanding the contraction we have
\begin{equation*}
	\nabla^\rho F_{u\rho} = \nabla^u F_{uu}+g^{ru}\nabla_u F_{ur}+g^{rr}\nabla_r F_{ur}+ g^{ab}\nabla_b F_{ua}\,.
\end{equation*}
The first contribution vanishes due to antisymmetry, while the others can be explicitly  written as
\begin{equation*}
	\nabla^\rho F_{u\rho} = -\partial_u F_{ur}+\partial_r F_{ur}+g^{ab}\nabla_b F_{ua}\,,
\end{equation*}
Lastly, the first one is just a boundary term when integrated over $u$, we are thus left with
\begin{equation}\label{eq. boundary mid step}
	\nabla^\rho F_{u\rho} = \partial_r F_{ur}+g^{ab}\nabla_b F_{ua}\,.
\end{equation}
We further constrain the expression by analyzing the decay properties of all of these contributions. Exploiting the decay properties of the stress-tensor and of the Killing vectors, see appendix \ref{app. Decaying properties of the stress tensor}, we find that, in general, the two-form components can grow \emph{at most} as
\begin{equation*}
	F_{ur}\sim r^{2-d}\,,\qquad F_{uA}\sim r^{4-d} \,.
\end{equation*}
This, allows to further exclude the first contribution of \eqref{eq. boundary mid step} as it scales as $r^{1-d}$. 
After all this procedure, we are thus left only with 
\begin{equation}\label{eq. boundary mid step 2}
	\nabla^\rho F_{u\rho} \sim g^{AB}\nabla_B F_{uA} \,.
\end{equation}
For later purposes, it is convenient to expand the covariant derivative and the metric in order to rewrite the expression in terms of the covariant derivative and the metric of the celestial sphere.
In this optic, the us first recall, for a generic $(0,2)$ tensor, expanding the covariant derivative with the Bondi metric, we have
\begin{equation*}
	\nabla_A K_{Bu}=-r \gamma_{AB}K_{uu} +D_A K_{Bu} + r\gamma_{AB}K_{ur}\,.
\end{equation*}
Contracting for $g^{AB}=r^{-2}\gamma^{AB}$, as in \eqref{eq. boundary mid step 2}, and specializing to $F$ we obtain
\begin{equation*}
	\frac{\gamma^{AB}\nabla_B F_{uA}}{r^2} = \frac{1}{r^2}D^A F_{uA}+\frac{d-2}{r}F_{uu}-\frac{d-2}{r}F_{ur}\,,
\end{equation*}
where the sign changed just because we swapped the indexes.
The second term just vanishes by anti-symmetry. We can thus see that the leading term is actually the first one and the last one scales as $\cO(r^{1-d})$. Therefore, we finally obtain
\begin{equation*}
	g^{AB}\nabla_B F_{uA} \sim  \frac{1}{r^2}D^A F_{uA}\,,
\end{equation*}
where $D^A$ is the covariant derivative on the $S^{d-2}$ sphere, see appendix \ref{app. bondi}.

\section{Decaying properties of the stress tensor}\label{app. Decaying properties of the stress tensor}
The definition of the detectors is linked, as we saw, to the evaluation of the charges at large values of the currents. In turns this leads to considering the evaluation of the stress tensor in this asymptotic expansion. In QFT theory, one typically evaluates these asymptotic feature relying on the Einstein equation, linking the asymptotic metric to the asymptotic expansion of the stress tensor. In CFT, however, one can exploit the conformal symmetry to actually constraints the way decay properties of the operator considered. Here, in turn, we show how these two setups allows us to obtain a large $r$ expansion for the stress tensor, hence point out towards the leading contributions that can appear in the \lr algebra discussed in subsections \ref{subsec. Detector algebra}, \ref{subsec. BMS algebra} and \ref{subsec. conformal BMS algebra}.

As anticipated, we can obtain the scaling behavior of the stress tensor by looking at the two-point function
\begin{equation*}
	\vev{T_{\mu\nu}(x_1)T_{\rho\sigma}(x_2)}=\frac{c}{|x_{12}|^{2d}}\Bigl( \frac{1}{2}(I_{\mu\sigma}(x_1,x_2)I_{\nu\rho}(x_1,x_2)+I_{\mu\rho}(x_1,x_2)I_{\nu\sigma}(x_1,x_2))-\frac{1}{d}\eta_{\mu\nu}\eta_{\sigma\rho}\Bigr)\,,
\end{equation*}
with 
\begin{equation*}
	I_{\mu\nu}(x_1,x_2)=\eta_{\mu\nu}-2\frac{x_{12\,\mu} x_{12\,\nu}}{x_{12}^2}\,.
\end{equation*}
We can now use
\begin{equation*}
	\vev{\text{T}_{\mu\nu}(x_1')\text{T}_{\rho\sigma}(x_2')}=J^\alpha_{1\,\mu} J^\beta_{1\,\nu} J^\gamma_{2\,\rho} J^\lambda_{2\,\sigma}\, \vev{T_{\alpha\beta}(x_1)T_{\gamma \lambda}(x_2)}\,,
\end{equation*}
where we defined the Jacobian 
\begin{equation*}
	J^\alpha_{i\,\mu} = \frac{\partial x_i^\alpha}{\partial x_i'^\mu}\,.
\end{equation*}
\excursus{Caveat on the change of coordinate}{Notice that here we cannot strictly apply the mapping to bondi as the 
\begin{equation*}
	\frac{\partial x^A}{\partial x'^B}\sim r\frac{\partial \hat n}{\partial \phi^B}
\end{equation*}
is proportional to $r$. Hence, in if we take $r=0$, the Jacobian just vanishes. We must therefore consider the two point}
Notice that the application of the Jacobian to the inverse vector simply gives
\begin{equation*}
\text{I}_{\mu\nu}(x_1',x_2')=	J^\alpha_{1\mu} J^\beta_{2\nu} I_{\alpha\beta} = g_{\mu\nu}(x_1',x_2')-2 \frac{\text{x}^1_\mu \text{x}^2_\nu}{x_{12}^2(x'_{12})}\,,
\end{equation*}
where we defined 
\begin{equation*}
	g_{\mu\nu}(x_1',x_2')=  \frac{\partial x_1^\alpha}{\partial x_1'^\mu} \frac{\partial x_2^\alpha}{\partial x_2'^\mu}\eta_{\alpha\beta} \,,\qquad\text{x}^i_\mu = \frac{\partial x_i^\alpha}{\partial x_i'^\mu}(x_{12})_\alpha\,,
\end{equation*}
we thus have
\begin{equation*}
	\!\!\!\!\!\vev{\text{T}_{\mu\nu}(x'_1)\text{T}_{\rho\sigma}(x'_2)}=\frac{c}{|x_{12}(x'_{12})|^{2d}}\Bigl( \frac{1}{2}(\text{I}_{\mu\sigma}(x_1',x_2')\text{I}_{\nu\rho}(x_1',x_2')+\text{I}_{\mu\rho}(x_1',x_2')\text{I}_{\nu\sigma}(x_1',x_2'))-\frac{1}{d}g_{\mu\nu}(x_1')g_{\sigma\rho}(x_2')\Bigr)\,.
\end{equation*}
We will not need to compute all the correlation function, but we will be interested on the asymptotic behavior of the latter in the large-$r$ limit.
We will therefore consider the limit
\begin{equation*}
	\lim_{r_1\rightarrow \infty} \vev{\text{T}_{\mu\nu}(x'_1)\text{T}_{\mu\nu}(x'_2)}\,.
\end{equation*}
 A simple example is given by
\begin{equation*}
	\vev{\text{T}_{uu}(x')\text{T}_{uu}(0)}\sim\frac{c}{(2 u r)^{d}}\Bigl( \frac{1}{2}(\text{I}_{uu}(x',0)\text{I}_{uu}(x',0)+\text{I}_{uu}(x',0)\text{I}_{uu}(x',0))-\frac{1}{d}g_{uu}(x')g_{uu}(0)\Bigr)\,,
\end{equation*}
where, given
\begin{equation*}
	I_{uu}(x',0)=-1-2\frac{(-(u+r))^2}{-u^2-2ur}\sim \frac{r}{u}\,,
\end{equation*}
implies that
\begin{equation}\label{eq. tuu limit}
	\vev{\text{T}_{uu}(x')\text{T}_{uu}(0)}\sim r^{-(d-2)} u^{-(d+2)}\,.
\end{equation}
In general, the second insertions must be hold away (even if sufficiently close) from the origin as some of the $\text{T}_{\mu\nu}(0)$ components may be vanishing. 
This way we can extract all the fall-off for the stress tensor that we need to consider in order to identify the leading contributions in the \lr charge operator algebra. Hereby we report all the decays, from faster to slower
\begin{align*}
	\vev{\text{T}_{rr}(x_1')\text{T}_{rr}(x_2')}&\sim r_1^{-(d+2)}\,,\\
	\vev{\text{T}_{ur}(x_1')\text{T}_{ur}(x_2')}&\sim r_1^{-d}\,,\\
	\vev{\text{T}_{ar}(x_1')\text{T}_{ar}(x_2')}&\sim r_1^{-d}\,,\\
	\vev{\text{T}_{ua}(x_1')\text{T}_{ua}(x_2')}&\sim r_1^{-(d-2)}\,,\\
	\vev{\text{T}_{ab}(x_1')\text{T}_{ab}(x_2')}&\sim r_1^{-(d-2)}\,.
\end{align*}

Given the scaling properties of the stress-tensor, we can now exploit them to obtain relations between different components by imposing traceless and conservation of the stress tensor. For example the traceless condition sets
\begin{equation*}
	g^{\mu\nu}T_{\mu\nu}=g^{uu}T_{uu}+g^{rr}T_{rr}+2g^{ur}T_{ur}+g^{AB}T_{AB} =0\,,
\end{equation*}
\begin{equation*}
	g^{\mu\nu}T_{\mu\nu}=T_{rr}-2T_{ur}+\frac{1}{r^2}\gamma^{AB}T_{AB}=0\,.
\end{equation*}
In the large $r$ limit we can read the constraint as a order-by-order constraint. We can thus match components having the same overall scaling dimension thus leading to constraints such as
\begin{equation}\label{eq. stress tenosor relation ur - ab}
	2T_{ur}\simeq\frac{1}{r^2}\gamma^{AB}T_{AB}\,,
\end{equation}
where both sides scales as $r^{-d}$ at leading order. We do not use the strict equality as a reminder that this expression is valid only in the large-$r$ limit where subleading contributions are neglected.

\section{From conformal Killing to diffeomorphism}\label{app. From conformal Killing to diffeomorphism}
We now want to show how one can extend the expression involving $\cR(Y^A)$ from just conformal Killing vectors $Y^A$ to arbitrary smooth vectors on the sphere $V^A(y)$. In particular we seek for a definition of
\begin{equation*}
	\cR(Y^A)=\lim_{r\rightarrow\infty}r^{d-2}\int du \Bigl( \frac{1}{d-2} u D_A Y^A T_{uu}  +Y^A T_{uA}\Bigr)\,,
\end{equation*}
where we replace the (conformal) Killing vector $Y^A$ by $V^A$
\begin{equation}\label{eq. def of R with V}
	\cR(V^A)=\lim_{r\rightarrow\infty}r^{d-2}\int du \Bigl( \frac{1}{d-2} u D_A V^A T_{uu}  +V^A T_{uA}\Bigr)
\end{equation}
and similar commutation relation holds for these expression. In order to do so, we first expand the vectors on the sphere on the span of conformal Killing vectors as
\begin{equation}\label{eq. V expansion}
    V^A = \sum_{\{i\}} c_{\{i\}}(y) Y^A_{\{i\}}(y)\,,
\end{equation}
where, as in the main text, we used $\{i\}$ to collect the different index structures of the (conformal) Killing vector with $Y_i^A=\xi_i^A$ and $Y_{ij}^A=\xi^A_{ij}$. With this expansion, the divergence term in \eqref{eq. def of R with V} reads
\begin{equation}\label{eq. D V expanded}
    D_AV^A = \sum_{\{i\}} c_{\{i\}}(y) D_AY^A_{\{i\}}+ \sum_{\{i\}}  Y^A_{\{i\}}D_Ac_{\{i\}}(y)\,,
\end{equation}
If the second term of this contribution vanishes, then, by linearity, the decomposition of the vector in terms of (conformal) Killing vectors leads to the expansion of the \lr operator
\begin{equation}\label{eq. R expansion}
    \cR(V^A)=\sum_{\{i\}} c_{\{i\}}(y) \cR(Y^A_{\{i\}})\,.
\end{equation}
Thus, the $\cR(Y^A_{\{i\}})$ are precisely those associated to the \lr charge operator and hence the commutator relations obtained can be straightforwardly extended also for cases in which $\cR$ is defined on generic vector on the sphere, as we are going to discuss later in this appendix. 

Before than that, however, we show explicitly how the second contribution
\begin{equation}\label{eq. second term vanishing}
    \sum_{\{i\}}  Y^A_{\{i\}}D_Ac_{\{i\}}(y)=0
\end{equation}
vanishes.

First of all, we begin by opening up the sum explicitly in terms of the (conformal) Killing vector 
\begin{equation*}
    \sum_i \xi^A_i D_Ac_i(y)+\sum_{i<j} \xi^A_{ij} D_Ac_{ij}(y)\,.
\end{equation*}
We also make the following ansatz for the coefficients
\begin{equation}\label{eq. ansatz}
    c_i(y)= \frac{D\cdot V}{d-2}n_i\,,\qquad   c_{ij}(y) = V\cdot \xi_{ij}\,,
\end{equation}
where we recall that $n_i$ is the component of the unit vector of the embedding; see App. \ref{app. bondi} and \ref{App. Conformal Killing vectors on the sphere}. We will see that these choices do not affect the generality of the statement. 
With this ansatz we can compute explicitly the two term thus obtaining that
\begin{align*}
    \sum_i \xi^A_i D_Ac_i(y) &= -D\cdot V\,,\\
    \sum_{i<j} \xi^A_{ij} D_Ac_{ij}(y)&=D\cdot V\,.
\end{align*}
In the first computation we used \eqref{eq. star} and \eqref{eq. star star} while in the second that $\xi^A_{ij}$ is Killing vector, hence $D_A\xi^B_{ij}=0$ and \eqref{eq. killing sum to metric}. 
This shows that the expression can indeed be consistently expanded. 

We now argue why the ansatz does not restrict the expansion of the smooth vector $V^A$. We can show this simply substituting the values of \eqref{eq. ansatz} explicitly in the decomposition. This leads to
\begin{equation*}
    V^A = \sum_{i}\frac{D\cdot V}{d-2}\,n_i \xi_i^A + \sum_{i<j}V_B \xi^A_{ij}\xi^B_{ij}\,.
\end{equation*}
Now, notice that the first term, besides the overall factor which does not depend on $i$, simply vanishes by \eqref{eq. star}. Instead, for the second one we can exploit the identity \eqref{eq. killing sum to metric} thus obtaining the identification
\begin{equation*}
    V^A = \gamma^{AB}V_B\,.
\end{equation*}
The outcome of this analysis is therefore that \emph{any} smooth vector on the sphere $V^A$ can be written as \eqref{eq. V expansion}, or, unpackaging the indexes, explicitly
\begin{equation}
    V^A =\sum_{i}c_i(y) \xi_i^A+ \sum_{i<j}c_{ij}(y)\xi^A_{ij}\,,
\end{equation}
with the coefficient that of \eqref{eq. ansatz}. Correspondingly, the \lr operator defined by any smooth vector can be expanded in terms of \lr charge operators as in \eqref{eq. R expansion}
If we thus consider \eqref{eq. [r,e] lightray algebra} for the smooth vector case. We can thus define 
\begin{equation*}
    [\cR(V^A(y_1)),\cE(y_2)] = \sum_{\{i\}} c_{\{i\}}(y_1)[ \cR(Y^A_{\{i\}}(y_1)),\cE(y_2)]\,,
\end{equation*}
which then reads
\begin{equation*}
   [\cR(V^A(y_1)),\cE(y_2)] = \sum_{{\{i\}}}\left( -i\frac{c_{{\{i\}}}(y_2)\psi_{{\{i\}}}(y_2)}{d-2}\hat{\delta}(y_{12})\cE(y_2)-i c_{{\{i\}}}(y_2) D_{y_2}^A\Bigl(\gamma_{AB}\hat{\delta}(y_{12})Y_{\{i\}}^B(y_2)\cE(y_2)\Bigr)\right)\,.
\end{equation*}
We can thus see that by definition we have now
\begin{equation*}
     \sum_{{\{i\}}}{c_{{\{i\}}}(y_2)\psi_{{\{i\}}}(y_2)} = D\cdot V = \psi_V
\end{equation*}
and since 
\begin{equation*}
    \sum_{\{i\}}  \xi^A_{\{i\}}D_Ac_{\{i\}}(y)=0\,,
\end{equation*}
we can pass $c_{\{i\}}(y)$ inside the derivative. We thus have, overall, 
\begin{equation}
	[\cR(V^A(y_1)),\cE(y_2)]=-i\frac{\psi_V(y_2)}{d-2}\hat{\delta}(y_{12})\cE(y_2)-i D_{y_2}^A\Bigl(\gamma_{AB}\hat{\delta}(y_{12})V^B(y_2)\cE(y_2)\Bigr)
\end{equation}
which is \eqref{eq. [r,e] lightray algebra} just with the replacement of $Y^A\rightarrow V^A$. We stress that, amazingly, even if $\cR(V)$ is not a \lr charge operator per se, it still satisfy the very same expression as if it was, without the addition of any other contribution, \eg the non-conservative $\cA$-term. 

Similar arguments works also when considering the smooth vector extension of \eqref{eq. [r,r] light-ray algebra}
\begin{equation*}
    [\cR(V^{(1)}(y_1)),\cR(V^{(2)}(y_2))]=  \sum_{\{i\}\{j\}} c^{(1)}_{\{i\}}(y_1)c^{(2)}_{\{j\}}(y_2)[\cR(Y^{(1)}_{\{i\}}(y_1)),\cR(Y^{(2)}_{\{j\}}(y_2))]\,.
\end{equation*}
In this case, we can again exploit \eqref{eq. second term vanishing} and delta function identities, such as
\begin{align*}
    -i \sum_{\{i\}} c^{(1)}_{\{i\}}(y_1) D_A^{(2)}\Bigl( Y_{\{i\}}^{(1)\,A}(y_2)\cR(V^{(2)}(y_2))\hat\delta(y_{12})\Bigr) &=-i D_A^{(2)}\Bigl( \sum_{\{i\}}  c^{(1)}_{\{i\}}(y_1) Y_{\{i\}}^{(1)\,A}(y_2)\cR(V^{(2)}(y_2))\hat\delta(y_{12})\Bigr)\\
    &= -i D_A^{(2)}\Bigl(  V^{(1)\,A}(y_2)\cR(V^{(2)}(y_2))\hat\delta(y_{12})\Bigr)\,,
\end{align*}
where in the first line we have already collected the $V^{(2)}$ contribution as in the previous example.
\excursus{brief check}{
\begin{equation*}
   \int dy_1 dy_2\, \partial^{(2)}_A(f(y_2) Y^A(y_2)\delta(y_{12}) ) \phi(y_1)\psi(y_2)=- \int dy_1 f(y_1) Y^A \phi(y_1)\partial_A \psi(y)
\end{equation*}
Similarly
\begin{equation*}
   \int dy_1 dy_2\, f(y_1) \partial^{(2)}_A( Y^A(y_2)\delta(y_{12}) ) \phi(y_1)\psi(y_2)=- \int dy_1 f(y_1) Y^A \phi(y_1) \partial_A\psi(y)
\end{equation*}
}

\section{The scalar contributions}\label{app. The scalar contributions}
We investigate in this appendix the role of \lr operators built out of free scalar. The purpose is to further constrain the operators allowed to appear in the commutator discussed in the main text.
We thus consider the case of a free scalar, hence with scaling dimensions
\begin{equation*}
    \Delta_\phi = \frac{d-2}{2}\,.
\end{equation*}
and the associated \lr operators
\begin{equation*}
    \cX(x^\perp) = \int dx^- (x^-)^p\, \phi(x^-,x^+=0,x^\perp)\,.
\end{equation*}
In general, we expect the integral to be convergent if
\begin{equation}\label{eq. boh2}
    p<\frac{d-4}{2}\,.
\end{equation}
Notice that since we are looking at a free scalar field, we can actually compute the expression explicitly by writing the fields in the usual free form
\begin{equation*}
    \phi(x) = \int \frac{dp^+ d^{d-2}p}{(2\pi)^{d-1}2 p^+ }\Bigl(e^{i p\cdot x}  a_p  + e^{-i p\cdot x} a_p^\dagger \Bigr)\,,
\end{equation*}
where, in light-cone coordinates 
\begin{equation*}
    p\cdot x=-\frac{1}{2}(x^+ p^- + x^- p^+)+x^Ap_A\,.
\end{equation*}
We can thus evaluate explicitly the light-ray operator. For example, for the $p=0$ case we obtain
\begin{equation*}
        \cX(x^\perp) = \int dx^-  \int \frac{dp^+ d p^- d\Omega_{d-3} }{(2\pi)^{d-1}}\frac{(p^+p^-)^\frac{d-4}{2}}{4}\Bigl(e^{-\frac{i}{2} x^- p^++i x^Ap_A}  a_p  + e^{\frac{i}{2} x^- p^+-i x^Ap_A} a_p^\dagger \Bigr)\,,
\end{equation*}
where we exploited the  null momentum condition for the free field, $|p_\perp|^2=p^+p^-$, to rewrite the integral measure in the orthogonal directions in radial coordinates and we specialized to the light-sheet $x^+=0$.  The evaluation of the \lr integral produces a delta function from the free waves, thus leading to
\begin{equation}\label{eq. X p=0}
        \cX(x^\perp) =   \int \frac{dp^+ d p^- d\Omega_{d-3} }{(2\pi)^{d-1}}\frac{(p^+p^-)^\frac{d-4}{2}}{4}4\pi \delta(p^+)\,\Bigl(e^{i x^Ap_A}  a_p  + e^{-i x^Ap_A} a_p^\dagger \Bigr)\,.
\end{equation}
When evaluating this for $d>4$, we thus see that it simply vanishes on correlation functions. 

With all these results we see that we can further constrain the appearance of these \lr when a scalar field is free. Wether this occurs or not clearly depends on which charges we pick. In general, we recall that since
\begin{equation*}
    \Delta_\cX= -1-p+\Delta_\phi\,,\qquad \Delta_\cX= \Delta_{\cQ}+\Delta_{\cQ'}-(d-2)-n\,,
\end{equation*}
the scaling dimension of the scalar field is fixed by
\begin{equation*}
    \Delta_\phi=  \Delta_{\cQ}+\Delta_{\cQ'}-(d-3)-n+p\,.
\end{equation*}
Therefore the field is free if
\begin{equation}\label{eq. boh1}
    \Delta_{\cQ}+\Delta_{\cQ'}-(d-3)-n+p = \frac{d-2}{2}\,.
\end{equation}
In the $[\cL_1,\cL_0]$ and $[\cL_1,\cL_1]$ cases for $n=2$ this occurs at $d=6$. Let us proceed in order by first considering $[\cL_1,\cL_0]$. In this case, we also know that the constraint $-1-p = b_{\cL_1}+b_{\cL_0}$ sets $p=0$. This leads to \eqref{eq. boh1} to be explicitly
\begin{equation*}
    d-2-n = \frac{d-2}{2}\,,
\end{equation*}
which for $n=2$ is satisfied by $d=6$. Now, for the discussion we did above, \eqref{eq. X p=0}, we see that $\cX$, for this particular value of $d$ just vanishes. Notice that for $d=6$ this was the only term permitted by symmetry and unitarity (since we had $n\leq(d-2)/2$ with $n$ even) and hence, excluding this contribution, makes the commutator exact. 

Now we can look at  $[\cL_1,\cL_1]$. Starting again from the boost charge,  $-1-p= 2b_{\cL_1}$ sets $p=1$. Moreover, \eqref{eq. boh1} leads to a free field for $n=2$ and $d=6$. Also in this case, we see that no converging operator is found to appear on the commutator as the bound \eqref{eq. boh2} is violated. Then, also in this case, the commutator is exact. 

We can thus conclude that even if the unitarity bound in principle allow additional terms for the commutators in $d=6$, these are built from scalar fields. As such, we can explicitly evaluate the \lr integral and we can show that they either vanish or diverge and thus are excluded from the allowed contributions. So the algebra $\sl(2,\bR)$ algebra discussed is exact also for $d=6$.

\bibliographystyle{utphys2}
\bibliography{refs}
\end{document}